\documentclass[lettersize,journal]{IEEEtran}
\usepackage{amsmath,amsfonts}
\usepackage{algpseudocode}
\usepackage{algorithm}
\usepackage{array}
\usepackage{textcomp}
\usepackage{bm}
\usepackage{stfloats}
\usepackage{url}
\usepackage{verbatim}
\usepackage{cite}
\usepackage{amssymb}
\usepackage{graphicx}
\usepackage{subfigure}
\usepackage{subcaption} % 导言区加上
\usepackage{booktabs}
\usepackage{makecell}
\usepackage{tabularx}
\usepackage{xcolor}
\begin{document}
%Feasibility-Aware Neural Unit-Demand Auctions for Composite Resource Provisioning in the Internet of Agents
%Composite Resource Optimization in the Internet of Agents: A Feasibility-Aware Neural Auction
%Feasibility-Aware Neural Auction for Resource-Capability-Aware Task Allocation in the Internet of Agents
%Feasibility-Aware Neural Auctions for Composite Resource Optimization in Internet of Agents
%Constrained
\title{Agent Capability as a Resource: Feasibility-Oriented Neural Auction for Capability-aware Task Allocation in Internet of Agents}
%~\IEEEmembership{,~IEEE,}
\author{Yongju Tong, Jiawen Kang, Ying-Jun Angela Zhang,~\IEEEmembership{Fellow,~IEEE}, Jianhang Tang, \\Xiaohuan Li, Shaobo Li, Dong In Kim,~\IEEEmembership{Life Fellow,~IEEE}
\thanks{Yongju Tong and Jiawen Kang are with the School of Automation, Guangdong University of Technology
, Guangzhou, China (e-mail: tongyongju1@mails.gdut.edu.cn; kavinkang@gdut.edu.cn).}
\thanks{Ying-Jun Angela Zhang is with the Department of Information Engineering, The Chinese University of Hong Kong, Hong Kong SAR (e-mail: yjzhang@ie.cuhk.edu.hk).}
\thanks{Jianhang Tang is with the State Key Laboratory of Public Big Data, Guizhou University, Guiyang 550025, China (e-mail: jhtang@gzu.edu.cn).}
\thanks{Xiaohuan Li is with the School of Information and Communication, Guilin University of Electronic Technology, Guilin 541004, China, and also with Guangxi Research Institute of Integrated Transportation Big Data, National Engineering Laboratory for Comprehensive Transportation Big Data Application Technology, Nanning 530001, China (e-mail: lxhguet@guet.edu.cn).}
\thanks{Shaobo Li is with Guizhou Institute of Technology and the State Key Laboratory of Public Big Data, Guizhou University, Guiyang 550025, China
(e-mail: lishaobo@gzu.edu.cn).}
\thanks{Dong In Kim is with the Department of Electrical and Computer Engineering, Sungkyunkwan University, Suwon 16419, South Korea (e-mail: dongin@skku.edu).}
%
        % <-this % stops a space
}



\maketitle

\begin{abstract}
The Internet of Agents (IoA) enables heterogeneous autonomous agents to collaborate and execute distributed tasks through wired/wireless connectivity. Unlike conventional resource orchestration, task execution in IoA depends on both wireless communication and computing resources and agent-specific perception, reasoning, and execution capabilities. Therefore, we propose a new resource-capability-aware task allocation framework for heterogeneous IoA networks. We jointly characterize the physical resources and capabilities of agents through resource-capability profiles and model task requirements accordingly to determine pairwise resource-capability feasibility. 
We then formulate the allocation problem as a unit-demand auction and develop a feasibility-oriented neural auction mechanism, which coordinates competition among demand agents requesting task execution for the limited resources and capabilities offered by supply agents.
The proposed auction jointly learns randomized allocation and demand-side payment rules to maximize expected auction platform revenue while incorporating resource-capability feasibility constraint into its allocation rule and enforcing ex-post individual rationality. Approximate dominant-strategy incentive compatibility is pursued through empirical regret constraints. To obtain more reliable regret estimates, we develop a hybrid multi-start best-misreport search method. Compared with single-start gradient-based search methods, the proposed method broadens coverage of the misreport space by combining global exploration with local gradient refinement, providing a stronger approximation of utility-maximizing misreports for regret-constrained mechanism learning. Experimental results show that the proposed method reduces mean empirical regret by 97.9\% with only a 2.0\% revenue decrease, while outperforming all three baselines in downstream tasks.
\end{abstract}

\begin{IEEEkeywords}
Internet of Agents, Resource-capability matching, Neural auction, Incentive mechanism
\end{IEEEkeywords}
\section{Introduction}
Recent advances in Generative Artificial Intelligence (GAI), foundation models, and autonomous agents are accelerating the emergence of the Internet of Agents (IoA), where distributed intelligent agents interact and collaborate through wired and wireless communication networks to accomplish complex tasks~\cite{11207716}. As increasingly capable AI models are deployed across self-driving vehicles, unmanned aerial vehicles, roadside units, and edge servers, heterogeneous network nodes are evolving from conventional information producers and consumers into autonomous agents capable of perception, reasoning, and execution~\cite{10909637}. Accordingly, intelligent task execution by the agents depends on both conventional communication, computation, memory resources, and also agent-specific capabilities. These capabilities include perception for acquiring or interpreting task-relevant information, reasoning for inference and planning, and execution for invoking tools and interacting with external environments~\cite{11207716}.
We jointly characterize the physical resources and capabilities of agents through resource-capability profiles, while describing each task by its corresponding resource-capability requirements. 

However, an individual agent may not possess all the physical resources and capabilities required to complete a complex intelligent task independently~\cite{10.1145/3706418}, which motivates inter-agent task delegation. We refer to the agent requesting physical resources and capabilities for its task as a demand agent and the task-executing agents as supply agents.
% This motivates inter-agent task delegation, where an agent delegates its task to other agents with sufficient physical resources and the required capabilities.
For example, a self-driving vehicle agent may delegate an intersection traffic decision task to a RoadSide Unit (RSU) agent by transmitting a task request together with visual data captured by its onboard cameras. The RSU agent, equipped with pre-deployed perception and reasoning models and task-response tools, analyzes the received visual information to identify traffic signals and surrounding road users, evaluates the traffic situation, and generates a driving recommendation. The resulting decision, such as stopping at an intersection due to a red traffic light or a crossing pedestrian, is returned to the vehicle agent through the V2X communication interface. Therefore, executing this task requires communication, computation, and memory resources for data exchange and model inference, together with perception, reasoning, and execution capabilities for traffic understanding, decision-making, and tool invocation.
%%%%%%%%%%%%%%%%%%%%
% For example, a self-driving vehicle delegates a scene-aware traffic assessment task to a roadside agent. Executing this task requires heterogeneous resources and capabilities, such as communication, computation, and memory resources for information exchange and model inference, as well as perception, reasoning, and execution capabilities for traffic understanding, decision-making, and tool invocation.
%%%%%%%%%%%%%%%%%%%%%%%

Since demand agents generate tasks with heterogeneous resource-capability requirements, while supply agent candidates possess different resource-capability profiles~\cite{11427326,11627952}, task allocation should first identify feasible demand-supply pairs.
Existing task allocation methods mainly determine task assignment based on only physical resources~\cite{10876797}, without considering capabilities required by the task and not modeling as explicit feasibility conditions. 
Consequently, a supply agent with sufficient physical resources may not be able to execute a task due to lack of required agent capabilities. 
This mismatch challenge makes conventional physical resource-based matching insufficient for emerging agent task allocation.
To address this challenge, we define pairwise resource-capability feasibility by jointly evaluating the physical resource and agent capability requirements of each agent task.

Pairwise feasibility identifies eligible demand-supply pairs but does not resolve competition among demand agents for limited supply agent resources and capabilities. 
Demand agents are self-interested participants and have different private valuations for different supply agents, reflecting their benefits from successful task execution~\cite{10266785}. To coordinate such competition, we formulate task allocation problem as a unit-demand auction model, where the network operator acts as the auctioneer and determines allocation probabilities and demand-side payments under unit-demand and supply-capacity constraints. Supply agents are treated as non-strategic providers of resources and capabilities, whereas demand agents may strategically misreport their private valuations to improve their utilities. Therefore, the auction mechanism should not only account for resource-capability feasibility, but also provide incentives for truthful bidding while guaranteeing nonnegative utility for participating demand agents. Existing auction-based resource allocation mechanisms mainly focus on conventional physical resources without considering agent-specific capabilities into allocation feasibility~\cite{11659573,9629303}. To address these challenges, we propose a feasibility-oriented neural unit-demand auction that maximizes expected auction platform revenue while enforcing pairwise allocation feasibility, ex-post Individual Rationality (IR), and approximate Dominant-Strategy Incentive Compatibility (DSIC). 

% Training neural auctions for approximate DSIC requires reliable estimation of the potential utility gain from strategic misreporting. Regret-based neural auction mechanism design approximates this gain by searching for a misreport that maximizes the utility of a demand agent while holding the reports of other demand agents fixed~\cite{10.1145/3630749}.Since neural allocation and payment rules generally induce non-convex utility functions over the report space, gradient-based best-misreport optimization may be sensitive to initialization and converge to suboptimal deviations. Suboptimal search results can lead to underestimated empirical regret and an overly optimistic assessment of incentive compatibility~\cite{you2026bridging}.
Achieving approximate DSIC in neural auctions requires reliable estimation of utility gains from strategic misreporting. Regret-based neural auction mechanisms estimate these gains by searching for utility-maximizing misreports while holding other demand agents' reports fixed~\cite{10.1145/3630749}. However, the non convex utility functions induced by neural allocation and payment rules make gradient-based misreport search sensitive to initialization, potentially leading to suboptimal deviations and underestimated empirical regret~\cite{you2026bridging}.
Prior studies have employed gradient-based optimization, learned misreporting strategies, and improved regret-aware training and validation to strengthen neural mechanism design~\cite{10.1145/3630749,NEURIPS2022_e0c07bb7}.
Nevertheless, insufficient exploration of profitable deviations may still underestimate incentive violations~\cite{you2026bridging}, highlighting the need for more reliable misreport search under resource-capability feasibility constraints. To address this challenge, we develop a hybrid multi-start best-misreport search method that constructs diverse candidate reports, selects multiple promising starting points according to both utility and diversity, and combines projected gradient-based local refinement with complementary derivative-free exploration using the cross-entropy method~\cite{deboer2005cem}.
% More recent work shows that approximate best-response optimization can substantially underestimate incentive violations when profitable deviations are insufficiently explored~\cite{you2026bridging}.
% The resulting challenge is to reliably identify profitable misreports under resource-capability feasibility constraints while achieving sufficiently broad exploration of the strategic report space.
% Therefore, we develop a hybrid multi-start best-misreport search method that constructs diverse candidate reports, selects multiple promising starting points according to both utility and diversity, and combines projected gradient-based local refinement with complementary derivative-free exploration using the cross-entropy method~\cite{deboer2005cem}. 
Integrating this search method into augmented-Lagrangian training provides a more effective approximation of utility-maximizing misreports, thereby mitigating empirical-regret underestimation caused by insufficient exploration of the strategic report space.
The main contributions of this paper are summarized as follows.
\begin{itemize}
    \item We propose a novel resource-capability-aware task allocation framework for heterogeneous IoA, where agents possess communication, computation, and memory resources together with perception, reasoning, and execution capabilities. Task requirements and agent profiles are represented within a unified model to determine pairwise resource-capability feasibility.
    % We characterize each supply agent’s composite resources and model each task through its corresponding resource and capability requirements, providing a unified representation for evaluating demand–supply compatibility and pairwise feasibility.
    \item To address competition among demand agents for resources and capabilities offered by supply agents, we propose a new feasibility-oriented neural unit-demand auction that jointly learns randomized allocation and demand-side payment rules to maximize expected auction platform revenue. The proposed auction incorporates auction platform-verified feasibility into its allocation rule, enforces ex-post IR, and promotes approximate DSIC through empirical regret constraints.
    % To address composite resource competition among demand agents, we propose a new feasibility-oriented neural unit-demand auction mechanism. The proposed auction jointly learns randomized one-to-one allocations and demand-side payments to maximize the expected auction platform revenue while ensuring pairwise allocation feasibility, ex-post IR, and approximate DSIC.
    \item To obtain more reliable regret estimates for enforcing approximate DSIC, we develop a hybrid multi-start best-misreport search method. Compared with single-start gradient-based search, the proposed method broadens the coverage of the misreport space and combines global exploration with local gradient refinement, thereby providing a stronger approximation of the utility-maximizing misreport for regret-constrained mechanism learning.
\end{itemize}
\begin{figure*}[!t]
    \centering
    \includegraphics[width=\textwidth]{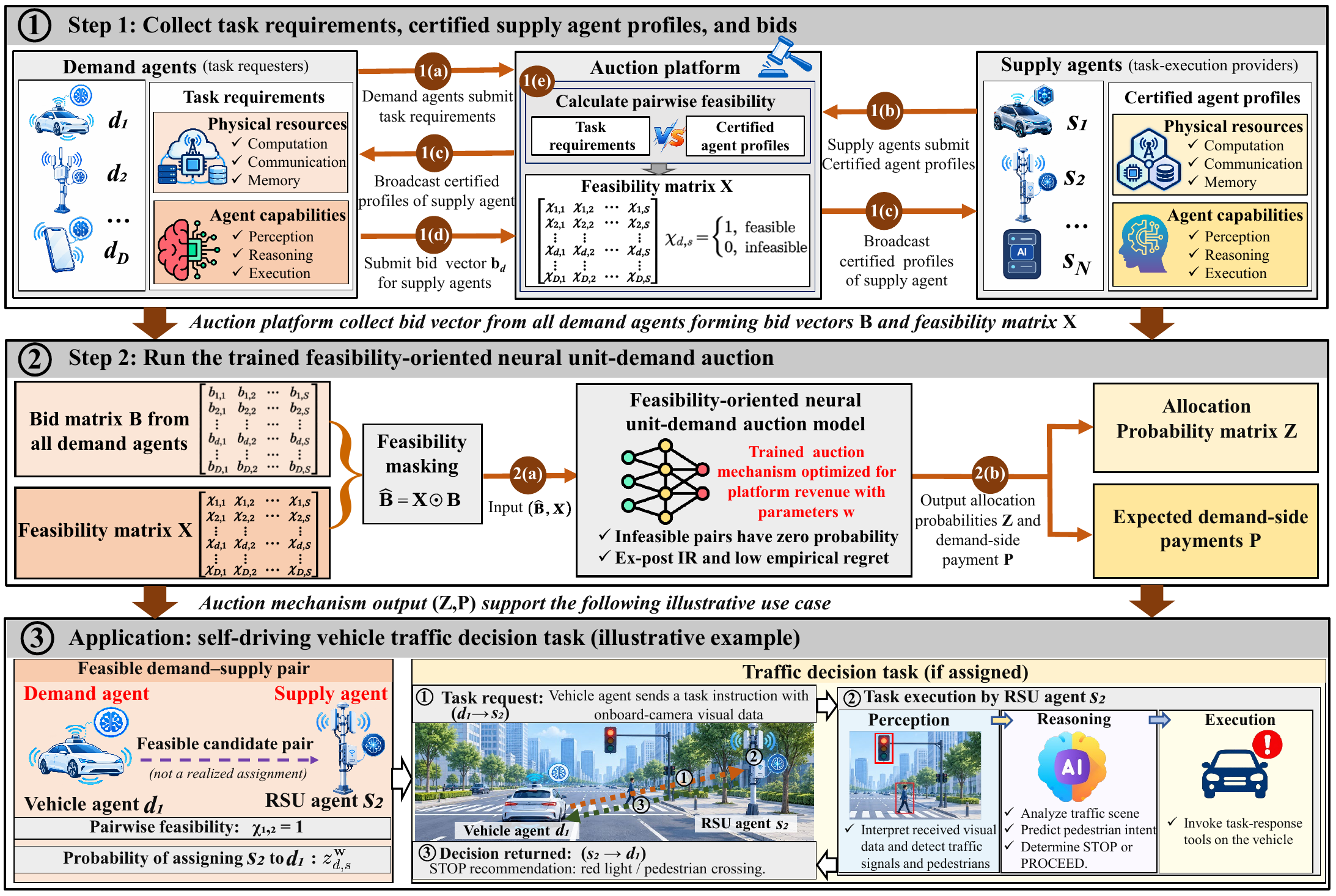}
    \caption{Illustration of the proposed feasibility-oriented neural auction framework for resource-capability-aware task allocation in heterogeneous IoA.}
    \label{fig:system_model}
\vspace{-0.5cm}
\end{figure*}
\section{Related Work}
\subsection{Internet of Agents}
Recent advances in GAI and autonomous agents are driving communication networks from device-centric connectivity toward agent-centric collaboration. Li et al. in \cite{10811956} introduced an Agent-as-a-Service framework for 6G edge networks, integrating AI agents into task planning, execution orchestration, and resource management. Wang et al. in \cite{11207716} systematically formulated the IoA paradigm and identified capability discovery, adaptive communication, task matching, coordination, and incentive mechanisms as key enablers for large-scale agent collaboration. Guo et al. in \cite{11427326} investigated agent capability discovery and proposed a task-driven framework for representing, advertising, and identifying heterogeneous agent capabilities. Zheng et al. in \cite{11454696} explored the networking architecture of large-scale IoA and emphasized autonomous inter-agent communication and real-time coordination. These studies establish foundations for agent interconnection, capability discovery, and task coordination. However, they do not explicitly model physical resources and agent-specific capabilities as joint task-execution conditions.
To address this gap, we jointly characterize physical resources and agent capabilities to determine pairwise resource-capability feasibility for task allocation in heterogeneous IoA.

\subsection{Resource Allocation for Edge Intelligence}
Resource allocation has been extensively investigated to support computation-intensive intelligent tasks at the network edge. Zhang et al. in~\cite{10817497} developed a multi-agent learning approach for joint task offloading and resource allocation to reduce delay and energy consumption in knowledge-defined edge networks. Nan et al. in \cite{10876797} considered imperfect information on task computing requirements and proposed a robust task-offloading and resource-allocation framework for edge intelligence systems. Wu et al. in~\cite{10972066} jointly optimized inference offloading and resource allocation for MEC-empowered AIGC services considering quality-of-experience requirements.
Despite addressing heterogeneous workloads and service performance, these studies primarily focus on physical resource conditions without explicitly incorporating agent-specific perception, reasoning, and execution capabilities as task-execution requirements.
This motivates resource-capability-aware task allocation that jointly considers physical resource sufficiency and agent capability compatibility.
% These studies  consider heterogeneous workloads, resource requirements, and service performance. Nevertheless, their task-allocation decisions are mainly based on physical resource conditions, whereas agent-specific perception, reasoning, and execution capabilities are not explicitly treated as task-execution requirements. 
% In heterogeneous IoA, sufficient physical resources do not necessarily imply that an agent possesses the capabilities required for task execution. These limitations motivate resource-capability-aware task allocation that jointly considers physical resource sufficiency and agent capability compatibility.

\subsection{Neural Auction Mechanism Design}
Auction mechanisms have been employed to coordinate competition for limited communication and computing resources. Wang et al.~\cite{10266785} developed a truthful auction mechanism considering flexible task offloading and edge-resource constraints, while Tong et al.~\cite{10608164} proposed a multi-attribute auction incorporating monetary and non-monetary attributes.
% Wang et al. in \cite{10266785} developed a truthful auction mechanism considering flexible task offloading and edge-resource constraints. Tong et al. in \cite{10608164} proposed a multi-attribute auction framework that incorporates monetary and non-monetary attributes into resource allocation.
For neural mechanism design, Dütting et al. in \cite{10.1145/3630749} proposed RegretNet to jointly learn allocation and payment rules for revenue maximization with empirical ex-post regret penalties. Ivanov et al. in \cite{NEURIPS2022_e0c07bb7} introduced RegretFormer and a regret-budget objective to regulate the revenue-regret tradeoff. Zhang et al. in \cite{ZHANG2026132355} further explored context and preference-aware representations for neural auction design. Reliable regret estimation remains challenging because searching for utility-maximizing misreports generally involves non-convex optimization over the report space.
You et al. in \cite{you2026bridging} showed that insufficient deviation search can underestimate incentive violations and developed an item-wise guided refinement method to improve regret estimation. Despite these advances, existing studies do not explicitly incorporate task-specific feasibility jointly determined by physical resources and agent capabilities in heterogeneous IoA. To address this limitation, we propose a feasibility-oriented neural unit-demand auction with pairwise resource-capability feasibility and a hybrid multi-start best-misreport search method for more reliable regret estimation over the admissible report domain.

\section{System Model}

%简单描述应用背景以及描述系统的参与方
\subsection{Network Model and Task Model}
Figure \ref{fig:system_model} illustrates the proposed resource-capability-aware task allocation framework in heterogeneous IoA. Let $\mathcal D=\{1,2,\ldots,D\}$ and $\mathcal S=\{1,2,\ldots,S\}$ denote the sets of demand agents and supply agents, respectively. Demand agent $d\in\mathcal D$ generates an intelligent task $\mathcal T_d=
\left(n_d^{\mathrm{in}},\,n_d^{\mathrm{out}},\, \mathbf q_{d}^{\mathrm{phy}},\,\mathbf a_d^{\mathrm{req}}
\right)$, where $n_d^{\mathrm{in}}$
and $n_d^{\mathrm{out}}$ denote the numbers of input and expected output tokens, respectively. 
The input tokens include task prompts, contextual information, and semantic representations of multimodal data such as images, audio, and sensing data.
% Specifically, $n_d^{\mathrm{in}}$ denotes the token length of the task prompt, contextual information, and semantic representations of multimodal inputs such as images, audio, and sensing data. 
The physical resource requirements of task $\mathcal T_d$ are represented by $\mathbf q_{d}^{\mathrm{phy}}=
\left[C_d^{\mathrm{req}},
R_{d}^{\mathrm{req,up}},
R_{d}^{\mathrm{req,down}},
\mathcal{M}_d^{\mathrm{req}}
\right]^{\mathsf T}$, where $C_d^{\mathrm{req}}$, $R_d^{\mathrm{req,up}}$, $R_d^{\mathrm{req,down}}$, and $\mathcal M_d^{\mathrm{req}}$ denote the required computation resource, uplink and downlink transmission rates, and memory resource, respectively.
% where $C_d^{\mathrm{req}}$ denotes the required computation resource, $R_{d}^{\mathrm{req,up}}$ and $
% R_{d}^{\mathrm{req,down}}$ denote the required uplink and downlink transmission rates, respectively. 
% $\mathcal{M}_d^{\mathrm{req}}$ denotes the required memory resource. 
In addition to physical resources, successful task execution requires task-specific agent capabilities. We mainly consider three agent capabilities, namely perception, reasoning, and execution. Accordingly, the capability requirements of task $\mathcal T_d$ are represented by $\mathbf a_d^{\mathrm{req}}=
\left[
a_d^{\mathrm{perc}},
a_d^{\mathrm{rea}},
a_d^{\mathrm{exec}}
\right]^{\mathsf T}$, where $a_d^{\mathrm{perc}}$ is the minimum perception capability required to acquire or interpret task-relevant environmental information, $a_d^{\mathrm{rea}}$ is the minimum reasoning capability required for inference, decision-making, and task planning, and $a_d^{\mathrm{exec}}$ denotes the minimum execution capability required to invoke external tools or application programming interfaces and produce actionable task results. Each capability requirement lies in $[0,1]$, where a larger value indicates a higher capability requirement~\cite{azevedo2021unified}.
\vspace{-0.1cm}
\subsection{Demand-Side Resource Requirements}
\subsubsection{Communication Requirement}
For task execution, the demand agent transmits the task instruction and associated multimodal inputs to the selected supply agent, while the generated result is returned to the demand agent. 
% In the vehicular application, the uplink information includes visual data captured by the vehicle's onboard camera and a traffic decision instruction, whereas the downlink information contains the resulting driving recommendation. 
We assume token-based semantic transmission, where task inputs are encoded into compressed semantic representations to reduce communication overhead~\cite{9398576}.
Let $\beta^{\mathrm{tok}}$ denote the average number of transmitted bits per semantic token, and let $\varpi_d^{\mathrm{up}},\varpi_d^{\mathrm{down}}\in(0,1]$ denote the uplink and downlink semantic-compression ratios, respectively. A smaller compression ratio leads to less transmitted information volume. The effective input and output token lengths after semantic compression are given by $\hat{n}_d^{\mathrm{in}}=\varpi_d^{\mathrm{up}} n_d^{\mathrm{in}}$ and $\hat{n}_d^{\mathrm{out}}=\varpi_d^{\mathrm{down}} n_d^{\mathrm{out}}$, respectively. The uplink and downlink communication volumes are
$L_d^{\mathrm{up}}=\beta^{\mathrm{tok}}\hat{n}_d^{\mathrm{in}}, L_d^{\mathrm{down}}=\beta^{\mathrm{tok}}\hat{n}_d^{\mathrm{out}}$.
Let $\tau_d^{\mathrm{up}}$ and $\tau_d^{\mathrm{down}}$ denote the maximum tolerable uplink and downlink transmission delays for task $\mathcal{T}_d$, respectively. Therefore, the corresponding requirements of minimum transmission-rate are
\begin{equation}
R_d^{\mathrm{req,up}}=\frac{L_d^{\mathrm{up}}}{\tau_d^{\mathrm{up}}},~R_d^{\mathrm{req,down}}=\frac{L_d^{\mathrm{down}}}{\tau_d^{\mathrm{down}}}.
\label{dealine-communication}
\end{equation}

\subsubsection{Computation Requirement}
The execution of task $\mathcal T_d$ involves model inference for task understanding, reasoning, and response generation. We adopt a decoder-only Transformer to estimate its dominant computational workload, comprising prefill and autoregressive decoding stages.
% We consider a decoder-only Transformer, which is widely adopted by modern large language models, to quantify the dominant computation requirement of each task. 
% The inference process consists of a prefill stage and an autoregressive decoding stage.
The computational workload is approximated in floating-point operations (FLOPs) based on the dominant matrix multiplications in the Transformer attention and feed-forward network (FNN) modules, excluding visual preprocessing, perception model, and tool-execution overheads.
Let $L$, $d^{\mathrm{m}}$, and $d^{\mathrm{att}}=n^{\mathrm{h}}d^{\mathrm{head}}$ denote the number of Transformer layers, hidden-state dimension, and total attention dimension, respectively, where $n^{\mathrm{h}}$ and $d^{\mathrm{head}}$ are the number of attention heads and dimension per head.
% Let $L$ denote the number of Transformer layers, $d^{\mathrm{m}}$ the hidden-state dimension, and $d^{\mathrm{att}}=n^{\mathrm{h}}d^{\mathrm{head}}$ the total attention dimension, where $n^{\mathrm{h}}$ and $d^{\mathrm{head}}$ denote the number of attention heads and the dimension of each head, respectively. The hidden dimension of the FFN is denoted by $d^{\mathrm{ff}}$.
The principal weight matrices in layer $l$ are $\bm W_Q^l,\bm W_K^l,\bm W_V^l\in \mathbb R^{d^{\mathrm{m}}\times d^{\mathrm{att}}},\bm W_O^l\in \mathbb R^{d^{\mathrm{att}}\times d^{\mathrm{m}}},\bm W_1^l
\in \mathbb R^{d^{\mathrm{m}}\times d^{\mathrm{ff}}},\bm W_2^l\in \mathbb R^{d^{\mathrm{ff}}\times d^{\mathrm{m}}}$.
Matrix-vector multiplication between $\bm A\in\mathbb R^{m\times n}$ and $\bm b\in\mathbb R^n$ requires $2mn$ FLOPs, while matrix-matrix multiplication between $\bm A\in\mathbb R^{m\times n}$ and $\bm B\in\mathbb R^{n\times p}$ requires $2mnp$ FLOPs~\cite{10759588}.
% For a matrix-vector multiplication with $\bm A\in\mathbb R^{m\times n}$ and $\bm b\in\mathbb R^n$, the computational cost is $2mn$ FLOPs. For $\bm A\in\mathbb R^{m\times n}$ and $\bm B\in\mathbb R^{n\times p}$, the matrix-matrix multiplication requires $2mnp$ FLOPs~\cite{10759588}.
During the prefill stage, the model processes all effective input tokens $\hat{n}_d^{\mathrm{in}}$ at once. Let $\bm X_d^l\in\mathbb R^{\hat{n}_d^{\mathrm{in}}\times d^{\mathrm{m}}}$ be the input to layer $l$. The query, key, and value matrices are
$\bm Q_d^l=\bm X_d^l\bm W_Q^l, \bm K_d^l=\bm X_d^l\bm W_K^l, \bm V_d^l=\bm X_d^l\bm W_V^l$.
The Q/K/V projections require $6\hat{n}_d^{\mathrm{in}}d^{\mathrm{m}}d^{\mathrm{att}}$ FLOPs. Computing the attention scores $\bm Q_d^l(\bm K_d^l)^{\mathsf T}$ and multiplying the normalized attention matrix by $\bm V_d^l$ requires $4(\hat{n}_d^{\mathrm{in}})^2d^{\mathrm{att}}$ FLOPs. The attention output is subsequently passed through the output projection $\bm W_O^l$, which requires $2\hat{n}_d^{\mathrm{in}}d^{\mathrm{att}}d^{\mathrm{m}}$ FLOPs. The FNN contains two linear transformations and requires $4\hat{n}_d^{\mathrm{in}}d^{\mathrm{m}}d^{\mathrm{ff}}$ FLOPs. Therefore, the computation workload of one Transformer layer during prefill is \cite{10759588}
\begin{equation}
\psi^{\mathrm{pre}}(\hat{n}_d^{\mathrm{in}})
=8\hat{n}_d^{\mathrm{in}} d^{\mathrm{m}}d^{\mathrm{att}}+4(\hat{n}_d^{\mathrm{in}})^2d^{\mathrm{att}}+4\hat{n}_d^{\mathrm{in}}d^{\mathrm{m}}d^{\mathrm{ff}}.
\end{equation}
The total prefill workload of task $\mathcal T_d$ is 
\begin{equation}
F_{d}^{\mathrm{pre}}
=L\psi^{\mathrm{pre}}(\hat{n}_d^{\mathrm{in}}).
\end{equation}
% During the autoregressive stage, each step generates one new token while attending to the historical input and generated tokens stored in the KV cache. 
After prefill, the model generates the remaining output tokens autoregressively using the KV cache.
Since the prefill stage produces the first output token, the subsequent stage contains $(n_d^{\mathrm{out}}-1)$ generation steps. During generation, the length of the historical context accessed by attention gradually increases from $\hat{n}_d^{\mathrm{in}}$ to approximately $(\hat{n}_d^{\mathrm{in}}+n_d^{\mathrm{out}})$. For model simplicity, the average historical context length is approximated as
$\bar n_d^{\mathrm{in,his}}
=\hat{n}_d^{\mathrm{in}}+\frac{n_d^{\mathrm{out}}}{2}$.
For one new token, the Q/K/V and output projections require $8d^{\mathrm{m}}d^{\mathrm{att}}$ FLOPs, attention operations over the cached context require $4\bar n_d^{\mathrm{in,his}}d^{\mathrm{att}}$ FLOPs, and the FFN requires $4d^{\mathrm{m}}d^{\mathrm{ff}}$ FLOPs.
Thus, the computation workload of one Transformer layer per autoregressive decoding step is~\cite{10759588}
% Therefore, the FLOPs of a single transformer decoder layer in one autoregressive generation step are~\cite{10759588}
\begin{equation}
\psi^{\mathrm{dec}}(\hat{n}_d^{\mathrm{in}},n_d^{\mathrm{out}})
=
8d^{\mathrm{m}}d^{\mathrm{att}}
+
4\bar n_d^{\mathrm{in,his}}d^{\mathrm{att}}
+
4d^{\mathrm{m}}d^{\mathrm{ff}}.
\end{equation}
Accordingly, the total autoregressive decoding workload is
% The total FLOPs required by the autoregressive stage of requested task $\mathcal T_d$ are
\begin{equation}
F_{d}^{\mathrm{dec}}
=L(n_d^{\mathrm{out}}-1)\psi^{\mathrm{dec}}(\hat{n}_d^{\mathrm{in}},n_d^{\mathrm{out}}).
\end{equation}
The total computation workload of task $\mathcal T_d$ is
% The LLM computational workload required to complete one generative inference run for requested task $\mathcal T_d$ on a Transformer model is
$F_{d}^{\mathrm{req}}
=F_{d}^{\mathrm{pre}}
+F_{d}^{\mathrm{dec}}$.
Given the maximum tolerable computation delay $T_d^{\mathrm{cmp}}$, the minimum computation rate is
\begin{equation}
C_{d}^{\mathrm{req}}
=\frac{F_{d}^{\mathrm{req}}}
{T_{d}^{\mathrm{cmp}}},
\label{dealine-computing}
\end{equation}
measured in FLOPs per second.

\subsubsection{Memory Requirement}
Executing task $\mathcal{T}_d$ requires memory for the model weights (i.e., attention and FNN weights) and KV cache. 
Let $b^{\mathrm{w}}$ be the number of bytes per model parameter, such that an $m\times n$ weight matrix occupies $b^{\mathrm{w}}mn$ bytes. 
% For an $m\times n$ matrix, the memory cost is $b^{\mathrm{w}} mn$ bytes. 
Each Transformer layer contains attention weights $\bm W_Q^l,\bm W_K^l,\bm W_V^l,\bm W_O^l$ with $4d^{\mathrm{m}}d^{\mathrm{att}}$ parameters and FFN weights $\bm W_1^l,\bm W_2^l$ with $2d^{\mathrm{m}}d^{\mathrm{ff}}$ parameters. Therefore, the memory space for the model weights is~\cite{pmlr-v202-sheng23a}
% In the transformer model, the attention weights of each layer include $\bm W_Q^l,\bm W_K^l,\bm W_V^l,\bm W_O^l$, comprising $4d^md^{\mathrm{att}}$ parameters and occupying $4b^{\mathrm{w}}d^md^{\mathrm{att}}$ bytes. 
% The FFN weights of each layer include $\bm W_1^l,\bm W_2^l$, comprising $2d^md^{\mathrm{ff}}$ parameters and occupying $2b^{\mathrm{w}}d^md^{\mathrm{ff}}$ bytes. Therefore, the memory space for the model weights is~\cite{pmlr-v202-sheng23a}
\begin{equation}
\mathcal{M}^{\mathrm{w}}=b^{\mathrm{w}}L\left(
4d^{\mathrm{m}}d^{\text{att}}
+
2d^{\mathrm{m}}d^{\mathrm{ff}}
\right).
\end{equation}
During autoregressive inference, the KV cache stores the key and value representations of the processed input and previously generated tokens for each Transformer layer~\cite{kwon2023efficient}.
Let $b^{\mathrm{KV}}$ denote the number of bytes used to store each key or value element.
% For task $\mathcal T_d$, the maximum cache length is determined by the effective input length $\hat{n}_d^{\mathrm{in}}$ and the generated output length $n_d^{\mathrm{out}}$.
% The corresponding KV-cache memory requirement is approximated as
Given the effective input length $\hat{n}_d^{\mathrm{in}}$ and output length $n_d^{\mathrm{out}}$, the KV-cache memory requirement is approximated as
\begin{equation}
\mathcal{M}_{d}^{\mathrm{KV}}
=
2b^{\mathrm{KV}}L d^{\mathrm{att}}
\left(\hat{n}_d^{\mathrm{in}}+n_d^{\mathrm{out}}\right).
\end{equation}
Therefore, the total memory requirement of executing task $\mathcal T_d$ is
$\mathcal{M}_d^{\mathrm{req}}
=\mathcal{M}^{\mathrm{w}}+\mathcal{M}_{d}^{\mathrm{KV}}$.
\vspace{-0.1cm}
\subsection{Supply-Side Physical Resources}
To evaluate whether supply agent $s\in\mathcal S$ can satisfy the physical resource requirements of task $\mathcal T_d$, we characterize its physical resource profile as
$\mathbf r_{d,s}^{\mathrm{phy}}=
\left[C_s^{\mathrm{avail}},
R_{d,s}^{\mathrm{up}},
R_{d,s}^{\mathrm{down}},
\mathcal M_s^{\mathrm{avail}}\right]^{\mathsf T}$,
where $C_s^{\mathrm{avail}}$ and $\mathcal M_s^{\mathrm{avail}}$ are the available computation rate and memory for model weights and the KV cache, respectively, while $R_{d,s}^{\mathrm{up}}$ and $R_{d,s}^{\mathrm{down}}$ are the uplink and downlink transmission rates between demand agent $d$ and supply agent $s$.

\subsubsection{Computation Resource}
Supply agents are equipped with heterogeneous inference hardware, resulting in different computational capacities. Let $C_s^{\mathrm{peak}}$ denote the peak computation rate of supply agent $s$, measured in FLOPs per second. In practice, only a fraction of the peak computation rate may be available for executing a new task due to concurrent workloads and system overhead. We introduce a computation availability factor $Q_s^{\mathrm{comp}} \in(0,1]$ to capture this fraction. Accordingly, the available computation rate is given by $C_s^{\mathrm{avail}}=Q_s^{\mathrm{comp}} C_s^{\mathrm{peak}}$.
% Supply agents may employ heterogeneous AI inference hardware with different computational capabilities. We characterize the inference hardware of supply agent $s$ by its peak computation rate $c$, measured in FLOPs per second. In practical A2A networks, the full peak throughput is generally unavailable to a newly requested task because of concurrent workloads, system overhead, and resource contention constraints. Let $Q_s^{\mathrm{comp}} \in(0,1]$ denote the computation availability factor. Therefore, the available computation rate is defined as $C_s^{\mathrm{avail}}=Q_s^{\mathrm{comp}} C_s^{\mathrm{peak}}$.

\subsubsection{Communication Resource}
The communication rates between demand agent $d$ and supply agent $s$ depend on their relative positions, wireless channel conditions, allocated bandwidth, and transmit powers.
Let $\mathbf D_d=\left(x_d,y_d\right)$ and $\mathbf D_s=\left(x_s,y_s\right)$ denote the positions of demand agent $d$ and supply agent $s$, respectively. The distance between the two agents is
$\ell_{d,s}=\left\|\mathbf D_d-\mathbf D_s\right\|_2$.
Following a log-distance path-loss model with log-normal shadowing \cite{wang2024sparse}, the large-scale path loss in dB is given by
\begin{equation}
PL_{d,s}
=
PL_{\mathrm{ref}}
+
10\alpha^{\mathrm{PL}}\log_{10}
\left(
\frac{\ell_{d,s}}{\ell_{\mathrm{ref}}}
\right)
+
\zeta_{d,s},
\end{equation}
where $PL_{\mathrm{ref}}$ denotes the path loss at the reference distance $\ell_{\mathrm{ref}}$, $\alpha^{\mathrm{PL}}$ is the path-loss exponent, and $\zeta_{d,s}\sim\mathcal N(0,\sigma_\zeta^2)$ represents log-normal shadowing in dB.
Considering small-scale fading~\cite{han2019efficient}, the uplink
channel coefficient is modeled as $h_{d,s}^{\mathrm{up}}\sim\mathcal{CN}\!\left(\mu_h,\sigma_h^2\right)$, where $\mu_h\neq0$ represents a dominant Line-of-Sight (LoS) component, while $\mu_h=0$ corresponds to Rayleigh fading without a dominant LoS component. 
The uplink channel power gain and Signal-to-Noise Ratio (SNR) are
$g_{d,s}^{\mathrm{up}}=10^{-\frac{PL_{d,s}}{10}}\left|h_{d,s}^{\mathrm{up}}\right|^2$
and
$\Gamma_{d,s}^{\mathrm{up}}=\frac{P_d^{\mathrm{up}}g_{d,s}^{\mathrm{up}}}{N_0W_{d,s}^{\mathrm{up}}}$,
where $P_d^{\mathrm{up}}$, $W_{d,s}^{\mathrm{up}}$, and $N_0$ are the uplink transmit power, allocated uplink bandwidth, and receiver noise power spectral density, respectively.
% The uplink channel power gain is
% $g_{d,s}^{\mathrm{up}}=10^{-\frac{PL_{d,s}}{10}}\left|h_{d,s}^{\mathrm{up}}\right|^2$.
% The uplink Signal-to-Noise Ratio (SNR) is
% $\Gamma_{d,s}^{\mathrm{up}}=\frac{P_d^{\mathrm{up}}g_{d,s}^{\mathrm{up}}}{N_0 W_{d,s}^{\mathrm{up}}}$,
% where $P_d^{\mathrm{up}}$ denotes the uplink transmit power of demand agent $d$, $W_{d,s}^{\mathrm{up}}$ is the allocated uplink bandwidth, and $N_0$ is the receiver noise power spectral density. 
The uplink transmission rate is
\begin{equation}
R_{d,s}^{\mathrm{up}}=W_{d,s}^{\mathrm{up}}\log_2(1+\Gamma_{d,s}^{\mathrm{up}}).
\end{equation}
Similarly, the downlink SNR is $\Gamma_{d,s}^{\mathrm{down}}=\frac{P_s^{\mathrm{down}}g_{d,s}^{\mathrm{down}}}{N_0 W_{d,s}^{\mathrm{down}}}$,
where $P_s^{\mathrm{down}}$, $W_{d,s}^{\mathrm{down}}$, and $g_{d,s}^{\mathrm{down}}$ denote the downlink transmit power, allocated bandwidth, and channel power gain, respectively. The corresponding downlink transmission rate is
$R_{d,s}^{\mathrm{down}}=W_{d,s}^{\mathrm{down}}\log_2(1+\Gamma_{d,s}^{\mathrm{down}})$.

\subsubsection{Memory Resources}
In addition to computation and communication resources, supply agent $s$ must provide sufficient memory for model inference.
Let $\mathcal M_s^{\mathrm{tot}}$ denote the total physical memory capacity of supply agent $s$.
Accounting for existing workloads and system overhead, the available memory for task execution is $\mathcal M_s^{\mathrm{avail}}=Q_s^{\mathrm{mem}}\mathcal M_s^{\mathrm{tot}}$,
where $Q_s^{\mathrm{mem}}\in(0,1]$ denotes the memory availability factor.
% Let $\mathcal M_s^{\mathrm{tot}}$ denote the total physical memory capacity of supply agent $s$, and let $Q_s^{\mathrm{mem}}\in(0,1]$ represent the fraction of memory available for task execution, accounting for existing workloads and system overhead. The available memory resource of supply agent $s$ is given by $\mathcal M_s^{\mathrm{avail}}=Q_s^{\mathrm{mem}}\mathcal M_s^{\mathrm{tot}}$.
\vspace{-0.1cm}
\subsection{Supply-Side Agent Capabilities}
% Beyond physical resources, a supply agent also needs its perception, reasoning, and execution capabilities to finish the given task.
% Agent-specific capabilities are represented by a auction platform-verified profile established before task allocation. 
% The Agent Card describes an agent's declared capabilities and skills \cite{ICLR2026_c6a4c60e}. The auction platform combines these declarations with their historical task performance, benchmark evaluations, and certification records to construct the capability profile.
Beyond physical resources, task execution requires perception, reasoning, and execution capabilities.
Before task allocation, the auction platform constructs verified capability profiles based on Agent Card declarations of capabilities and skills~\cite{ICLR2026_c6a4c60e}, historical task performance, benchmark evaluations, and certification records.
The capability profile of supply agent $s$ is defined as
$\mathbf c_{s}^{\mathrm{cap}}=
\left[
c_s^{\mathrm{perc}},
c_{s}^{\mathrm{rea}},
c_s^{\mathrm{exec}}
\right]^{\mathsf T}
$,
where $c_s^{\mathrm{perc}}$, $c_{s}^{\mathrm{rea}}$, and $c_s^{\mathrm{exec}}$ denote the normalized perception, reasoning, and execution capabilities of supply agent $s$, respectively. Besides, $c_s^{\mathrm{perc}}, c_{s}^{\mathrm{rea}}, c_s^{\mathrm{exec}}\in[0,1]$, a higher value indicates stronger capability in the corresponding dimension.

\subsubsection{Perception Capability}
The perception capability of supply agent $s$ reflects its ability to process and interpret task-relevant sensory or multimodal information from its own sensors or demand agents using pre-deployed perception models.
To account for heterogeneity in supported modalities, perception models, and performance, we adopt a five-level classification (L1--L5), ranging from basic information interpretation to complex scene understanding~\cite{Putnoki2026}.
The auction platform certifies the perception level as
% The perception capability level of supply agents is determined through auction platform certification as
$\ell_s^{\mathrm{perc}}
=\Gamma_{\mathrm{perc}}\!\left(\mathcal E_s^{\mathrm{perc}}\right)$, where $\ell_s^{\mathrm{perc}}\in\{1,2,3,4,5\}$.
% \begin{equation}
% \ell_s^{\mathrm{perc}}
% =
% \Gamma_{\mathrm{perc}}\!\left(\mathcal E_s^{\mathrm{perc}}\right),
% \quad
% \ell_s^{\mathrm{perc}}\in\{1,2,3,4,5\}.
% \label{perc}
% \end{equation}
% A higher level indicates that the supply agent can acquire, fuse, and understand more comprehensive task-relevant information and support more complex perception tasks. 
A higher level indicates stronger performance in recognizing, integrating, and interpreting task-relevant information from supported input modalities.
Here, $\Gamma_{\mathrm{perc}}(\cdot)$ denotes the auction platform-verified perception capability level certification function and $\mathcal E_s^{\mathrm{perc}}$ represents the information for capability assessment, including supported input modalities, deployed perception models, and historical perception performance.
% Based on predefined criteria, it maps the perception capability certification information $\mathcal E_s^{\mathrm{perc}}$ of each supply agent to one of the five capability levels. Specifically, the perception capability certification information of supply Agent $s$ is represented as $\mathcal E_s^{\mathrm{perc}}
% =\left(
% \mathcal M_s^{\text{sense}},
% \mathcal F_s,
% \mathcal H_s^{\mathrm{perc}},
% \mathcal V_s^{\mathrm{perc}}
% \right)$, where $\mathcal M_s^{\text{sense}}$ is the set of available sensing modalities, $\mathcal F_s$ is the physical or logical information range observable, $\mathcal H_s^{\mathrm{perc}}$ contains historical perception records, and $\mathcal V_s^{\mathrm{perc}}$ contains verifiable information such as sensor configuration and calibration status. 
The perception level is normalized as
\begin{equation}
c_s^{\mathrm{perc}}=
\frac{\ell_s^{\mathrm{perc}}}{5},~c_s^{\mathrm{perc}}\in
\{\frac{1}{5},\frac{2}{5},\frac{3}{5},\frac{4}{5},1
\},
\end{equation}
where $c_s^{\mathrm{perc}}$ denotes the normalized perception capability, with higher values indicating stronger perception capability.

\subsubsection{Reasoning Capability}
After acquiring and interpreting task-relevant information, supply agent $s$ employs its reasoning model to perform inference, make decisions, and plan subsequent actions. Effective reasoning requires not only accurate task completion but also efficient reasoning-token usage, since the token budget affects both reasoning performance and computational cost~\cite{han-etal-2025-token}. Accordingly, the reasoning capability of supply agent $s$ is evaluated based on task correctness and reasoning-token efficiency. As future task outcomes are unavailable before matching, the auction platform uses historical reasoning records and benchmark evaluations.
% Since the reasoning outcomes of future tasks are unavailable before matching, the auction platform assesses this capability using historical reasoning records and benchmark evaluations.
Let $J_s$ denote the number of reasoning tasks used to evaluate supply agent $s$, and let $j\in\{1,2,\ldots, J_s\}$ index these tasks. 
For each evaluation task $j$, supply agent $s$ predicts a reasoning-token budget and performs inference subject to the predicted budget. Let $\widehat{N}_{s,j}$ denote the actual number of reasoning tokens consumed under the predicted budget, and $N_{s,j}^{*}$ denote the estimated minimum reference token consumption required for correct task completion.
Motivated by \cite{Pan2026SlowThinking}, the reasoning performance of supply agent $s$ on task $j$ is calculated as
\begin{equation}
r_{s,j}^{\mathrm{rea}}=o_{s,j}\exp\!\left[
-\lambda_N
\left(
\dfrac{\widehat N_{s,j}-N_{s,j}^{*}}
{N_{s,j}^{*}+\epsilon}
\right)^2
\right],
\end{equation}
where $o_{s,j}\in\{0,1\}$ is the correctness indicator, which equals $1$ if the reasoning result is correct and $0$ otherwise. $\lambda_N >0$ controls the penalty for deviations from the reference token consumption, and $\epsilon >0$ ensures numerical stability. The overall reasoning capability of supply agent $s$ is calculated by averaging its performance across all evaluation tasks as
\begin{equation}
c_s^{\mathrm{rea}}
=
\frac{1}{J_s}
\sum_{j=1}^{J_s}
r_{s,j}^{\mathrm{rea}}.
\end{equation}
A higher $c_s^{\mathrm{rea}}$ indicates more reliable reasoning performance with token consumption closer to the minimum reference level.
\subsubsection{Execution Capability}
% 在完成感知和推理后，供给方 Agent 还需要将推理结果转化为实际可执行操作。在通用无线 A2A 场景中，执行操作可以包括调用网络状态查询接口、设备控制接口、数据库或知识库、环境信息服务、任务规划工具、无线消息接口以及结构化结果生成模块。ReAct 等 Agent 方法将外部工具或环境交互视为智能体完成任务的核心行动过程；ToolLLM 和 AgentBench 等工作则通过真实 API 调用、交互轨迹和任务完成结果评价智能体的工具使用能力.因此，本文从调用正确性和实际执行成功性两个方面评价供给方 Agent 的执行能力。
% After perception and reasoning, a supply agent must translate its decisions into executable operations or valid task outputs. Depending on the requested task, these operations may include invoking external tools, APIs, databases, device-control interfaces, or structured-output modules. 
% Therefore, reasoning correctness alone does not guarantee successful task completion. The supply agent must also select the appropriate tool, generate a valid invocation, and ensure that the operation is successfully executed. Accordingly, the execution capability of a supply agent is defined as its ability to correctly invoke task-relevant tools or APIs and obtain valid execution results. Since the execution outcome of the current task cannot be observed before matching, the auction platform evaluates this capability in advance based on historical execution logs, standard tool-use benchmarks, or trusted certification tests. The certified execution capability score is then recorded in the Agent Card's capability profile for subsequent task matching.
%qin2024toolllm
After perception and reasoning, a supply agent translates decisions into executable operations or valid task outputs, such as invoking tools or APIs, accessing databases, controlling devices, or generating structured responses.
Since correct reasoning alone does not ensure successful execution, we evaluate execution capability based on valid tool or API invocation and successful task-related operations~\cite{qin2024toolllm}.
As future execution outcomes are unavailable before matching, the auction platform assesses this capability using historical execution records, standardized tool-use benchmarks, and certification tests, with the resulting score included in the supply agent's capability profile.
% After perception and reasoning, a supply agent must translate its decisions into executable operations or valid task outputs. Depending on the task, this may involve invoking external tools or APIs, accessing databases, controlling devices, or generating structured outputs. However, correct reasoning alone does not guarantee successful task execution, which also requires appropriate tool selection, valid invocation requests, and successful operations. Motivated by tool-use evaluation \cite{qin2024toolllm}, we assess execution capability through valid tool or API invocation
% and successful task-related execution.
% Since the execution outcome of a requested task is unknown before matching, the auction platform assesses this capability using historical execution records, standardized tool-use benchmarks, and certification tests. The resulting capability score is recorded in the supply agent's capability profile for subsequent task matching.
Let $J_s^{\mathrm{exec}}$ denote the number of execution tasks used to evaluate supply agent $s$, with $i\in\{1,2,\ldots,J_s^{\mathrm{exec}}\}$. Each evaluation task $i$ involves $K_{s,i}^{\mathrm{exec}}$ tool or API invocations, indexed by $m\in\{1,2,\ldots,K_{s,i}^{\mathrm{exec}}\}$. The execution performance of the $m$-th invocation in task $i$ is evaluated as
\begin{equation}
r_{s,i,m}^{\mathrm{exec}}=\delta_{s,i,m}^{\mathrm{call}}\delta_{s,i,m}^{\mathrm{run}},
\end{equation}
where $r_{s,i,m}^{\mathrm{exec}}\in\{0,1\}$ denotes the invocation success indicator. Specifically, $\delta_{s,i,m}^{\mathrm{call}}\in\{0,1\}$ equals 1 if the appropriate tool or API is selected and the invocation request contains valid parameters and formatting, and 0 otherwise. Similarly, $\delta_{s,i,m}^{\mathrm{run}}\in\{0,1\}$ equals 1 if the operation is successfully executed and produces a valid task-related result, and 0 otherwise.
Therefore, the overall execution capability of supply agent $s$ is calculated as the weighted average of its invocation performance across all evaluation tasks, defined as
\begin{equation}
c_s^{\mathrm{exec}}
=
\frac{
\sum_{i=1}^{J_s^{\mathrm{exec}}}
\sum_{m=1}^{K_{s,i}^{\mathrm{exec}}}
\omega_{s,i,m}^{\mathrm{exec}}
r_{s,i,m}^{\mathrm{exec}}
}{
\sum_{i=1}^{J_s^{\mathrm{exec}}}
\sum_{m=1}^{K_{s,i}^{\mathrm{exec}}}
\omega_{s,i,m}^{\mathrm{exec}}
},
\end{equation}
where $\omega_{s,i,m}^{\mathrm{exec}}>0$ is the weight assigned to the $m$-th
invocation of evaluation task $i$, reflecting factors such as invocation complexity, task importance, or record recency. A higher $c_s^{\mathrm{exec}}$ indicates greater performance in generating valid tool invocations and successfully completing task-related operations.

\subsection{Feasibility-Oriented Matching and Valuation Model}
\subsubsection{Pairwise Feasibility}
% Based on the demand-side task requirements and the supply-side resource-capability profiles established above, we evaluate whether each supply agent can satisfy the conditions required to execute a given task. Since sufficient physical resources do not necessarily imply the availability of the required agent capabilities, pairwise feasibility must account for both physical resource sufficiency and capability compatibility. 
We evaluate pairwise feasibility by jointly considering demand-side task requirements and supply-side resource-capability profiles, since sufficient physical resources do not necessarily ensure capability compatibility.
For each demand-supply pair $(d,s)$, physical resource feasibility is defined as
\begin{equation}
\chi_{d,s}^{\mathrm{phy}}=\mathbb I(\mathbf r_{d,s}^{\mathrm{phy}}\succeq\mathbf q_{d}^{\mathrm{phy}}),
\label{phy_feasibility}
\end{equation}
where $\chi_{d,s}^{\mathrm{phy}}\in\{0,1\}$ 
indicates whether the available computation, uplink and downlink transmission rates, and memory meet the task requirements, $\mathbb I(\cdot)$ is the indicator function, and $\succeq$ denotes componentwise inequality.
% indicates whether the available physical resources satisfy the task requirements, $\mathbb I(\cdot)$ denotes the indicator function, and $\succeq$ represents componentwise inequality.
This condition also ensures deadline satisfaction.
Specifically, let $T_d^{\mathrm{deadline}}=\tau_d^{\mathrm{up}}+T_d^{\mathrm{cmp}}+\tau_d^{\mathrm{down}}$ denote the deadline of task $\mathcal T_d$.
According to Eqs. (\ref{dealine-communication}) and (\ref{dealine-computing}), any physically feasible pair $(d,s)$ satisfies
$T_{d,s}^{\mathrm{actual}}
=\frac{L_d^{\mathrm{up}}}{R_{d,s}^{\mathrm{up}}}
+\frac{F_d^{\mathrm{req}}}{C_s^{\mathrm{avail}}}
+\frac{L_d^{\mathrm{down}}}{R_{d,s}^{\mathrm{down}}}
\leq \tau_d^{\mathrm{up}}+T_d^{\mathrm{cmp}}
+\tau_d^{\mathrm{down}}
=T_d^{\mathrm{deadline}}$.
% This condition requires the available computation rate, uplink and downlink transmission rates, and memory capacity to simultaneously meet their corresponding minimum requirements. The physical resource feasibility condition in (\ref{phy_feasibility}) also accounts for the required task completion deadline. Let $T_d^{\mathrm{deadline}}$ denote the deadline of task $\mathcal T_d$, i.e., $T_d^{\mathrm{deadline}}=\tau_d^{\mathrm{up}}+T_d^{\mathrm{cmp}}+\tau_d^{\mathrm{down}}$. According to (\ref{dealine-communication}) and (\ref{dealine-computing}), for any physically feasible demand-supply pair $(d,s)$, the actual total deadline satisfies 
% $T_{d,s}^{\mathrm{actual}}
% =\frac{L_d^{\mathrm{up}}}{R_{d,s}^{\mathrm{up}}}
% +\frac{F_d^{\mathrm{req}}}{C_s^{\mathrm{avail}}}
% +\frac{L_d^{\mathrm{down}}}{R_{d,s}^{\mathrm{down}}}
% \leq \tau_d^{\mathrm{up}}+T_d^{\mathrm{cmp}}
% +\tau_d^{\mathrm{down}}
% =T_d^{\mathrm{deadline}}$. 
% Therefore, satisfying the physical resource feasibility condition also ensures that the task meets its deadline requirement. 
Similarly, agent capability feasibility is given by
\begin{equation}
\chi_{d,s}^{\mathrm{cap}}=\mathbb I(\mathbf c_{s}^{\mathrm{cap}}\succeq\mathbf a_{d}^{\mathrm{req}}),
\end{equation}
where $\chi_{d,s}^{\mathrm{cap}}\in\{0,1\}$ indicates whether the perception, reasoning, and execution capabilities of supply agent $s$ satisfy the corresponding task requirements. The overall resource-capability feasibility of the pair $(d,s)$ is defined as
\begin{equation}
\chi_{d,s}=\chi_{d,s}^{\mathrm{phy}}\chi_{d,s}^{\mathrm{cap}},
\end{equation}
where $\chi_{d,s}\in\{0,1\}$ equals $1$ only when both physical resource and capability requirements are satisfied. The auction platform verifies these indicators before allocation and incorporates them into the valuation and auction models to exclude infeasible demand-supply pairs.

\subsubsection{Resource-Capability Similarity}
% The pairwise feasibility conditions established above identify the supply agents that satisfy the minimum requirements of each task. However, feasible supply agents may differ in how closely their physical resources and capabilities match the task requirements. To capture these differences, we separately evaluate physical resources and agent-specific capability similarity. Since physical resources differ in units and numerical ranges, dimension-wise min–max normalization is applied to the demand-side requirement vector and the supply-side resource vector using the same predefined bounds for corresponding dimensions. The resulting normalized vectors are denoted by 
% $\tilde{\mathbf q}_{d}^{\mathrm{phy}}$ and $\tilde{\mathbf r}_{d,s}^{\mathrm{phy}}$, respectively. 
Pairwise feasibility identifies supply agents meeting the minimum task requirements, but feasible agents may differ in their resource-capability alignment. Therefore, we evaluate physical resource and agent capability similarities separately. To account for differences in units and scales, we apply dimension-wise min--max normalization to demand-side physical requirements and supply-side resources using the same predefined bounds for each dimension, yielding $\tilde{\mathbf q}_{d}^{\mathrm{phy}}$ and $\tilde{\mathbf r}_{d,s}^{\mathrm{phy}}$, respectively. The physical resource similarity is measured using cosine similarity as~\cite{benrjeb2025fog}
\begin{equation}
S_{d,s}^{\mathrm{phy}}
=
\frac{
\left(\tilde{\mathbf q}_{d}^{\mathrm{phy}}\right)^{\mathsf T}
\tilde{\mathbf r}_{d,s}^{\mathrm{phy}}
}{
\left\|\tilde{\mathbf q}_{d}^{\mathrm{phy}}\right\|_2
\left\|\tilde{\mathbf r}_{d,s}^{\mathrm{phy}}\right\|_2+\epsilon
},
\end{equation}
where $S_{d,s}^{\mathrm{phy}}\in[0,1]$ denotes the physical resource similarity of demand-supply pair $(d,s)$, and $\left\|\cdot\right\|_2$ represents the Euclidean norm. 
% A higher similarity indicates closer alignment between the relative physical resource requirements and the available resource profile. 
Since the agent-specific capability requirements and supply-side capability profiles are already normalized to $[0,1]$, their similarity is directly calculated as
\begin{equation}
S_{d,s}^{\mathrm{cap}}
=
\frac{
\left(\mathbf a_d^{\mathrm{req}}\right)^{\mathsf T}
\mathbf c_s^{\mathrm{cap}}
}{
\left\|\mathbf a_d^{\mathrm{req}}\right\|_2
\left\|\mathbf c_s^{\mathrm{cap}}\right\|_2+\epsilon
},
\end{equation}
where $S_{d,s}^{\mathrm{cap}}\in[0,1]$ measures the alignment between the required and available perception, reasoning, and execution capabilities.
Combining both similarities with pairwise feasibility, the resource-capability matching score is
% Combining these two measures with pairwise feasibility, the resource-capability matching score is 
\begin{equation}
M_{d,s}=\chi_{d,s}\left[\lambda S_{d,s}^{\mathrm{phy}}+(1-\lambda)S_{d,s}^{\mathrm{cap}}\right],
\end{equation}
where $\lambda\in[0,1]$ controls the relative importance of physical resource and capability similarity. Infeasible demand-supply pairs receive zero matching scores, while feasible pairs are differentiated according to their resource-capability alignment.

\subsubsection{Valuation Model}
% The resource-capability matching score reflects the suitability of a supply agent for executing a requested task. However, the value that a demand agent derives from successful task execution also depends on its private preferences. To account for both factors, we define the valuation of demand agent $d$ for supply agent $s$ as
To account for both resource-capability matching and private preferences, we define the valuation of demand agent $d$ for supply agent $s$ as
$v_{d,s}=V_d^{\mathrm{base}}M_{d,s}$,
where $V_d^{\mathrm{base}}\in[0,1]$ denotes the private base value for successful completion of task $\mathcal T_d$, independent of the selected supply agent, and $M_{d,s}$ is the resource-capability matching score.
% where $v_{d,s}$ is the valuation of demand agent $d$ for task execution by supply agent $s$, and $V_d^{\mathrm{base}}\in[0,1]$ is its private base value for successful completion of task $\mathcal{T}_d$, independent of the selected supply agent. 
Thus, infeasible pairs have zero valuation, while higher matching scores yield higher valuations for feasible pairs.
The private valuation vector of demand agent $d$ is $\mathbf v_d=\left[v_{d,1},v_{d,2},\dots, v_{d,S}\right]^{\mathsf T}$. Since each demand agent requires at most one supply agent to execute its task, these valuations are mutually substitutable rather than additive, making $\mathbf v_d$ a unit-demand valuation vector for the subsequent auction. 
% Accordingly, $\mathbf v_d$ represents the private unit-demand valuation vector of demand agent $d$, which serves as its valuation input to the subsequent auction formulation.
% The value obtained by a demand agent from task offloading depends not only on whether the task can be completed but also on the suitability of the selected supply agent. Let $V_d^{\mathrm{base}}>0$ denote the private base value of demand agent $d$ for successfully completing task $\mathcal T_d$ under an feasible match. This base value reflects the intrinsic importance and urgency of the task,  which is independent of the supply agent. Therefore, the valuation of demand agent $d$ for receiving service from supply agent $s$ is defined as $v_{d,s}=V_d^{\mathrm{base}}M_{d,s}$.
% The private valuation vector of demand agent $d$ over all candidate supply agents is represented as
% $\mathbf v_d=\left[v_{d,1},v_{d,2},\dots, v_{d,S}\right]^{\mathsf T}$.
% % \begin{equation}
% %     \mathbf v_d=\left[v_{d,1},v_{d,2},\dots, v_{d,S}\right]^{\mathsf T}.
% % \end{equation}
% Since each demand agent requires only one supply agent to complete its task, the valuations $v_{d,s}$ are mutually substitutable rather than additive. Consequently, $\mathbf v_d$ constitutes the private unit-demand valuation of demand agent $d$, which is used in the subsequent unit-demand auction formulation. 

\section{Mechanism Design for Task Allocation}
% In heterogeneous IoA, multiple demand agents may compete for the limited task-execution services offered by supply agents. Since demand agents have private valuations and may bid strategically, auction model provides a suitable mechanism for coordinating resource allocation and payments while addressing bidding incentives.
% Each supply agent provides an indivisible task-execution service supported by its available physical resources and capabilities. As each demand agent requires at most one service and each supply agent can execute at most one requested task in each auction round, we formulate the competition as a unit-demand auction.
% Building on the pairwise resource-capability feasibility and valuation models established in the above sections, we propose a feasibility-oriented neural unit-demand auction that jointly learns randomized allocation and demand-side expected payment rules to maximize the expected auction platform revenue. 
% The proposed mechanism enforces allocation feasibility and ex-post IR by construction while reducing incentive violations through regret-constrained training. Unlike the standard neural unit-demand auction in \cite{10.1145/3630749}, whose allocation architecture enforces the unit-demand and supply-capacity constraints, the proposed auction further incorporates a pairwise allocation feasibility constraint to ensure that only demand–supply pairs satisfying the required physical-resource and agent-capability conditions can be allocated.
In heterogeneous IoA, self-interested demand agents with private valuations compete for limited task-execution services, motivating auction-based allocation to coordinate payments and bidding incentives. Each supply agent offers an indivisible service supported by its physical resources and capabilities. Since each demand agent requires at most one service and each supply agent serves at most one task per auction round, we formulate a unit-demand auction. Building on the above feasibility and valuation models, we propose a feasibility-oriented neural unit-demand auction that jointly learns randomized allocation and demand-side expected payment rules to maximize expected platform revenue. The mechanism enforces allocation feasibility and ex-post IR by construction while promoting approximate DSIC through regret-constrained training. Unlike the standard neural unit-demand auction in~\cite{10.1145/3630749}, which enforces unit-demand and supply-capacity constraints, our mechanism additionally incorporates pairwise resource-capability feasibility to exclude assignments that fail physical-resource or agent-capability requirements.

\subsection{Unit-Demand Auction Formulation}
Each demand agent $d\in\mathcal D$ privately observes its valuation vector $\mathbf v_d$ and submits a bid vector $\mathbf b_d=[b_{d,1},b_{d,2},\ldots,b_{d,S}]^{\mathsf T}$, where $b_{d,s}\in[0,1]$ denotes its reported valuation for the resources and capabilities of supply agent $s$. Strategic bidding may result in $\mathbf b_d\neq\mathbf v_d$.
% In the proposed auction, each demand agent $d\in\mathcal{D}$ privately observes its valuation vector $\mathbf v_d$ and submits a bid vector $\mathbf b_d=\left[b_{d,1},b_{d,2},\dots, b_{d,S}\right]^{\mathsf T}$, where $b_{d,s}\in[0,1]$ denotes its reported valuation for the physical resources and capabilities offered by supply agent $s$.
% Since demand agents may act strategically, the submitted bid vector may differ from the true valuation vector, i.e., $\mathbf b_d \ne \mathbf v_d$. 
The bid profile submitted by all demand agents is  $\mathbf{B}\triangleq \left[b_{d,s}\right]_{D\times S}$, with the $d$-th row given by $\mathbf{b}_d^{\mathsf T}$, while the truthful valuation profile is $\mathbf V=\left[\mathbf v_1,\dots, \mathbf v_D\right]^{\mathsf T}$. In addition to the strategic bid profile, the auctioneer maintains a platform-verified feasibility matrix $\mathbf X\triangleq \left[\chi_{d,s}\right]_{D\times S}$, where $\chi_{d,s}$ is the pairwise indicator established by the physical resources and capability conditions. 
Because the task requirements and supply-side resource-capability profiles used to construct $\mathbf X$ are verified by the auction platform, the matrix cannot be modified through a strategic bid deviation. 
After obtaining the bid profile and the feasibility matrix, the auction platform constructs the feasibility-masked bid vector of demand agent $d$ and the corresponding feasibility-masked bid profile as
$\widehat{\mathbf b}_d
=
\bm\chi_d\odot\mathbf b_d,~
\widehat{\mathbf B}
=
\mathbf X\odot\mathbf B$,
where $\odot$ denotes elementwise multiplication. Thus, the processed bid for demand–supply pair $(d,s)$ is $\widehat b_{d,s}=\chi_{d,s}b_{d,s}$. It follows that $\chi_{d,s}=0 \Rightarrow \widehat b_{d,s}=0$, regardless of the bid reported by the demand agent. In particular, the truthful masked profile satisfies $\widehat{\mathbf V}=\mathbf X\odot\mathbf V=\mathbf V$.

The feasibility-oriented neural unit-demand auction is expressed as $\mathcal{A}^{\mathbf w}=(\mathbf Z^{\mathbf w},\mathbf P^{\mathbf w})$, where $\mathbf Z^{\mathbf w}$ is the randomized allocation rule, $\mathbf P^{\mathbf w}$ is the demand-side payment rule, and $\mathbf w$ denotes all trainable mechanism parameters. 
Given the feasibility-masked bid profile $\mathbf B$ and feasibility matrix $\mathbf X$, the allocation rule returns the randomized allocation matrix $\mathbf Z^{\mathbf w}(\widehat{\mathbf B},\mathbf X)=\left[z_{d,s}^{\mathbf w}(\widehat{\mathbf B},\mathbf X)\right]_{D\times S}$, where $z_{d,s}^{\mathbf w}(\widehat{\mathbf B},\mathbf X)\in[0,1]$ is the probability that supply agent $s$ is assigned to demand $d$. The payment rule returns the demand-side payment vector $\mathbf P^{\mathbf w}(\widehat{\mathbf B},\mathbf X)=\left[p_1^{\mathbf w}(\widehat{\mathbf B},\mathbf X),\dots,p_D^{\mathbf w}(\widehat{\mathbf B},\mathbf X)\right]^{\mathsf T}$, where $p_d^{\mathbf w}(\widehat{\mathbf B},\mathbf X)\ge0$ is the expected payment charged to the demand agent $d$. Each valid allocation must satisfy
\begin{subequations}
\label{system_constraint}
\begin{align}
0\le z_{d,s}^{\mathbf w}(\widehat{\mathbf B},\mathbf X)
&\le \chi_{d,s},
&&\forall d\in\mathcal D,\ s\in\mathcal S,
\label{eq:allocation_feasibility}\\
\sum_{s\in\mathcal S}
z_{d,s}^{\mathbf w}(\widehat{\mathbf B},\mathbf X)
&\le 1,
&&\forall d\in\mathcal D,
\label{eq:demand_constraint}\\
\sum_{d\in\mathcal D}
z_{d,s}^{\mathbf w}(\widehat{\mathbf B},\mathbf X)
&\le 1,
&&\forall s\in\mathcal S.
\label{eq:supply_constraint}
\end{align}
\end{subequations}
The constraint (\ref{eq:allocation_feasibility}) is the pairwise allocation feasibility constraint. The constraint (\ref{eq:demand_constraint}) is the unit-demand constraint to ensure that each demand agent can be matched with at most one supply agent. The constraint (\ref{eq:supply_constraint}) ensures that each supply agent can serve at most one demand agent in each auction round. The expected utility of demand agent $d$ with true valuation vector $\mathbf v_d$ under $\mathcal{A}^{\mathbf w}$ is defined as
\begin{equation}
u_d^{\mathbf w}
\left(\mathbf v_d;\widehat{\mathbf B},\mathbf X\right)
=\sum_{s\in\mathcal S}
z_{d,s}^{\mathbf w}(\widehat{\mathbf B},\mathbf X)v_{d,s}
-
p_d^{\mathbf w}(\widehat{\mathbf B},\mathbf X).
\label{eq:demand-utility}
\end{equation}
Given the auction platform-verified and non-strategic feasibility matrix, the mechanism is DSIC if truthful bidding maximizes the expected utility of every demand agent, regardless of the bids submitted by the other demand agents, namely
\begin{equation}
u_d^{\mathbf w}(\mathbf v_d;\widehat{\mathbf B}(\mathbf v_d,\mathbf B_{-d};\mathbf X),\mathbf X) \ge u_d^{\mathbf w}(\mathbf v_d;\widehat{\mathbf B}(\mathbf b_d^{'},\mathbf B_{-d};\mathbf X),\mathbf X),
\label{DSIC}
\end{equation}
where $\mathbf B_{-d}$ denotes the collection of bids submitted by all demand agents other than $d$, and $\mathbf b_d^{'}$ is an alternative bid vector submitted by demand agent $d$. In addition, the mechanism is ex-post IR if truthful participation obtains a nonnegative utility, which is expressed as 
\begin{equation}
    u_d^{\mathbf w}\left(\mathbf v_d;\widehat{\mathbf B}(\mathbf v_d,\mathbf B_{-d};\mathbf X),\mathbf X\right) \ge 0.
\label{IR}
\end{equation}
Since truthful bidding is a dominant strategy under DSIC, the auction platform revenue can be evaluated at the truthful valuation profile.
In a DSIC auction, it is in the best interest of each demand agent to bid truthfully. Therefore, conditioned on the auction platform-verified feasibility matrix $\mathbf X$, the auction platform revenue under valuation profile $\mathbf V$ is given by $\sum_{d\in\mathcal D}p_d^{\mathbf w}
\left(\mathbf V,\mathbf X\right)$. The proposed auction aims to optimize the mechanism parameters $\mathbf w$ to maximize the expected auction platform revenue subject to allocation feasibility, DSIC, and ex-post IR constraints
\begin{equation}
\begin{aligned}
\max_{\mathbf w}\quad
&
\mathbb E_{(\mathbf V,\mathbf X)\sim\mathcal F}
\left[
\sum_{d\in\mathcal D}
p_d^{\mathbf w}(\mathbf V,\mathbf X)
\right]\\
\text{s.t.}\quad
&
\eqref{system_constraint},
\eqref{DSIC}
\ \text{and}\
\eqref{IR},
\end{aligned}
\label{eq:auction-objective}
\end{equation}
where $\mathbb E$ denotes expectation and $\mathcal F$ is the joint distribution of private valuation profiles and feasibility matrix.

\subsection{Allocation and Payment Rules}
\label{sec:allocation-payment-rules}
Building on the unit-demand allocation and payment parameterization of RegretNet~\cite{10.1145/3630749}, we incorporate auction platform-verified pairwise feasibility. The proposed auction is parameterized by an allocation subnetwork and a payment-factor subnetwork, with trainable parameters $\mathbf w_A$ and $\mathbf w_P$, respectively, such that $\mathbf w=(\mathbf w_A,\mathbf w_P)$. Both subnetworks receive the feasibility-masked bid profile and the verified feasibility matrix through the common input
$\mathbf q(\widehat{\mathbf B},\mathbf X)=[\operatorname{vec}(\widehat{\mathbf B})^{\mathsf T},\operatorname{vec}(\mathbf X)^{\mathsf T}]^{\mathsf T}\in\mathbb R^{2DS}$,
where $\operatorname{vec}(\cdot)$ denotes vectorization in a fixed order. 

\subsubsection{Feasibility-oriented allocation rule}
The allocation subnetwork first maps the common input to a hidden representation. Let
$\mathbf h_A^{(0)}=\mathbf q(\widehat{\mathbf B},\mathbf X)$. Its hidden layers are given by $\mathbf h_A^{(\ell)}=\phi\!\left(\mathbf W_A^{(\ell)}\mathbf h_A^{(\ell-1)}+\mathbf c_A^{(\ell)}\right)$, where $\ell=1,\ldots,L_A$ indexes the hidden layers and $\mathbf h_A^{(\ell)}$ is the output of hidden layer $\ell$.
% \begin{equation}
% \mathbf h_A^{(\ell)}
% =
% \phi\!\left(
% \mathbf W_A^{(\ell)}\mathbf h_A^{(\ell-1)}
% +
% \mathbf c_A^{(\ell)}
% \right),
% \qquad
% \ell=1,\ldots,L_A,
% \label{eq:allocation-hidden-layers}
% \end{equation}
$\mathbf W_A^{(\ell)}$ and $\mathbf c_A^{(\ell)}$ are the weight matrix and bias vector of layer $\ell$, respectively, $\phi(\cdot)$ is a hyperbolic tangent activation function, and $L_A$ is the number of hidden layers. 
% In our implementation, the allocation subnetwork contains two hidden layers, each with $100$ neurons, and uses the hyperbolic tangent activation function.
To allow agents to remain unmatched, we introduce a dummy demand agent indexed by $0$ and a dummy supply agent indexed by $0$, and define $\overline{\mathcal D}=\{0\}\cup\mathcal D,\overline{\mathcal S}=\{0\}\cup\mathcal S$~\cite{10.1145/3630749}.
For each real supply agent, the dummy demand agent absorbs the probability that the supply agent remains unallocated. Similarly, for each real demand agent, the dummy supply agent absorbs the probability that the demand agent remains unmatched. 
% These dummy agents serve only as slack outcomes in the corresponding normalization operations and do not represent strategic participants.
The dummy nodes are introduced solely to represent the unmatched outcomes of real agents and do not participate strategically in the auction. Therefore, the final allocation representation $\mathbf h_A^{(L_A)}$ is fed into two separate output heads. 
The supply-capacity head produces the unnormalized logit matrix $\mathbf L^{\mathrm{sup}}=[\ell_{d,s}^{\mathrm{sup}}]\in\mathbb R^{(D+1)\times S}$ for $d\in\overline{\mathcal D}$ and $s\in\mathcal S$, while the unit-demand head produces $\mathbf L^{\mathrm{dem}}=[\ell_{d,s}^{\mathrm{dem}}]\in\mathbb R^{D\times(S+1)}$ for $d\in\mathcal D$ and $s\in\overline{\mathcal S}$.
Here, $\ell_{d,s}^{\mathrm{sup}}$ and $\ell_{d,s}^{\mathrm{dem}}$ denote the unnormalized allocation logits for the respective heads. Both matrices are parameterized by the final hidden representation $\mathbf h_A^{(L_A)}$ and the allocation-subnetwork parameters $\mathbf w_A$.
% The first head produces one unnormalized allocation score for each pair $(d,s)\in\overline{\mathcal D}\times\mathcal S$, whereas the second produces one unnormalized allocation score for each pair
% $(d,s)\in\mathcal D\times\overline{\mathcal S}$. The resulting raw logit matrices are
% \begin{equation}
% \begin{aligned}
% \mathbf L^{\mathrm{sup}}
% &=
% \left[\ell_{d,s}^{\mathrm{sup}}\right]_{
% d\in\overline{\mathcal D},\,s\in\mathcal S}
% \in\mathbb R^{(D+1)\times S},\\
% \mathbf L^{\mathrm{dem}}
% &=
% \left[\ell_{d,s}^{\mathrm{dem}}\right]_{
% d\in\mathcal D,\,s\in\overline{\mathcal S}}
% \in\mathbb R^{D\times(S+1)},
% \end{aligned}
% \label{eq:allocation-logits}
% \end{equation}
% where $\ell_{d,s}^{\mathrm{sup}}$ denotes the unnormalized allocation logit associated with demand agent $d$ and real supply agent $s$ in the supply-capacity output head, while $\ell_{d,s}^{\mathrm{dem}}$ denotes the unnormalized allocation logit associated with real demand agent $d$ and supply agent $s$ in the unit-demand output head. Both logit matrices are parameterized by the final hidden representation $\mathbf h_A^{(L_A)}$ and the allocation-subnetwork parameters $\mathbf w_A$.
Before normalization, the logits associated with infeasible demand--supply pairs are masked out. For the supply-side head, the masked logits are defined as
% \begin{equation}
% \widetilde{\ell}_{d,s}^{\mathrm{sup}}
% =
% \begin{cases}
% \ell_{d,s}^{\mathrm{sup}},
% & d=0 \ \text{or}\ \chi_{d,s}=1,\\
% -\infty,
% & d\in\mathcal D \ \text{and}\ \chi_{d,s}=0,
% \end{cases}
% \qquad
% s\in\mathcal S.
% \label{eq:supply-masked-logits}
% \end{equation}
\begin{equation}
\widetilde{\ell}_{d,s}^{\mathrm{sup}}
=
\begin{cases}
\ell_{d,s}^{\mathrm{sup}},
& d=0 \ \text{or}\ \bigl(d\in\mathcal D,\ \chi_{d,s}=1\bigr),\\
-\infty,
& d\in\mathcal D,\ \chi_{d,s}=0.
\end{cases}
\label{eq:supply-masked-logits}
\end{equation}
For the demand-side head, the masked logits are defined as
\begin{equation}
\widetilde{\ell}_{d,s}^{\mathrm{dem}}
=
\begin{cases}
\ell_{d,s}^{\mathrm{dem}},
& s=0 \ \text{or}\ \bigl(s\in\mathcal S,\ \chi_{d,s}=1\bigr),\\
-\infty,
& s\in\mathcal S,\chi_{d,s}=0.
\end{cases}
\label{eq:demand-masked-logits}
\end{equation}
% Because every normalization includes a feasible dummy entry, its
% denominator always contains at least one finite logit. In numerical
% implementation, the value $-\infty$ is realized through a standard
% masked-softmax operation.
For each real supply agent $s\in\mathcal S$, the supply-side logits are normalized over the extended set of demand agents as
\begin{equation}
\alpha_{d,s}^{\mathbf w_A}
(\widehat{\mathbf B},\mathbf X)
=
\frac{
\exp\!\left(\widetilde{\ell}_{d,s}^{\mathrm{sup}}\right)
}{
\displaystyle
\sum_{d'\in\overline{\mathcal D}}
\exp\!\left(\widetilde{\ell}_{d',s}^{\mathrm{sup}}\right)
},
\qquad
d\in\overline{\mathcal D}.
\label{eq:supply-normalized-allocation}
\end{equation}
Hence, $\sum_{d\in\overline{\mathcal D}}
\alpha_{d,s}^{\mathbf w_A}
(\widehat{\mathbf B},\mathbf X)
=1$.
Similarly, for each real demand agent $d\in\mathcal D$, the demand-side logits are normalized over the extended set of supply
agents as
\begin{equation}
\beta_{d,s}^{\mathbf w_A}
(\widehat{\mathbf B},\mathbf X)
=
\frac{
\exp\!\left(\widetilde{\ell}_{d,s}^{\mathrm{dem}}\right)
}{
\displaystyle
\sum_{s'\in\overline{\mathcal S}}
\exp\!\left(\widetilde{\ell}_{d,s'}^{\mathrm{dem}}\right)
},
\qquad
s\in\overline{\mathcal S},
\label{eq:demand-normalized-allocation}
\end{equation}
which gives $\sum_{s\in\overline{\mathcal S}}
\beta_{d,s}^{\mathbf w_A}
(\widehat{\mathbf B},\mathbf X)
=1$.
For every $d\in\mathcal D$ and $s\in\mathcal S$, the final allocation probability is defined as
\begin{equation}
z_{d,s}^{\mathbf w_A}
(\widehat{\mathbf B},\mathbf X)
=
\min\Bigl\{
\alpha_{d,s}^{\mathbf w_A}
(\widehat{\mathbf B},\mathbf X),
\beta_{d,s}^{\mathbf w_A}
(\widehat{\mathbf B},\mathbf X)
\Bigr\}.
\label{eq:feasibility-aware-allocation}
\end{equation}
%\chi_{d,s}
% Although infeasible pairs have already been excluded from both
% softmax operations, the final multiplication by $\chi_{d,s}$ provides
% an additional numerical safeguard and makes the allocation probability
% of every infeasible pair exactly zero.
Therefore, the resulting allocation rule satisfies the allocation constraint (\ref{system_constraint}) by construction.

\subsubsection{Demand-side payment rule}
The payment subnetwork outputs a payment fraction rather than the payment amount, which is combined with the allocation probabilities to determine expected payment of each demand agent. The payment subnetwork first maps the common input to a separate hidden representation. Given $\mathbf h_P^{(0)}=\mathbf q(\widehat{\mathbf B},\mathbf X)$, its hidden layers are computed as $\mathbf h_P^{(\ell)}=\phi\!\left(\mathbf W_P^{(\ell)}\mathbf h_P^{(\ell-1)}+\mathbf c_P^{(\ell)}\right)$, where $\ell=1,\ldots,L_P$ indexes the hidden layers, $\mathbf W_P^{(\ell)}$ and $\mathbf c_P^{(\ell)}$ denote the corresponding weight matrix and bias vector, respectively. $\phi(\cdot)$ is the hyperbolic tangent activation function.
% Its hidden layers are given by
% \begin{equation}
% \mathbf h_P^{(\ell)}
% =
% \phi\!\left(
% \mathbf W_P^{(\ell)}\mathbf h_P^{(\ell-1)}
% +
% \mathbf c_P^{(\ell)}
% \right),
% \qquad
% \ell=1,\ldots,L_P,
% \label{eq:payment-hidden-layers}
% \end{equation}
% where $\mathbf h_P^{(\ell)}$ is the output of hidden layer $\ell$, $\mathbf W_P^{(\ell)}$ is the corresponding weight matrix, $\mathbf c_P^{(\ell)}$ is the bias vector, $L_P$ is the number of hidden layers, and $\phi(\cdot)$ is a hyperbolic tangent function.
% In our implementation, the payment-factor subnetwork also contains two hidden layers, each with $100$ neurons, and uses the hyperbolic tangent activation function.
% The output layer generates one scalar logit for each demand agent. Applying an element-wise sigmoid function obtains the payment fraction vector
The output layer applies an element-wise sigmoid function to obtain the payment fraction vector
\begin{equation}
\boldsymbol{\gamma}^{\mathbf w_P}
(\widehat{\mathbf B},\mathbf X)
=
\sigma\!\left(
\mathbf W_P^{\mathrm{out}}
\mathbf h_P^{(L_P)}
+
\mathbf c_P^{\mathrm{out}}
\right),
\label{eq:payment-fraction}
\end{equation}
where $\sigma(t)=1/(1+\exp(-t))$, $\mathbf W_P^{\mathrm{out}}$ and $\mathbf c_P^{\mathrm{out}}$ are the
output-layer weight matrix and bias vector, respectively.
The $d$-th component, $\gamma_d^{\mathbf w_P}(\widehat{\mathbf B},\mathbf X)$, determines the fraction of demand agent $d$'s reported expected allocation value collected by the auction platform.
Accordingly, the expected payment of demand agent $d$ is defined as
\begin{equation}
p_d^{\mathbf w}
(\widehat{\mathbf B},\mathbf X)
=
\gamma_d^{\mathbf w_P}
(\widehat{\mathbf B},\mathbf X)
\sum_{s\in\mathcal S}
z_{d,s}^{\mathbf w_A}
(\widehat{\mathbf B},\mathbf X)
\widehat b_{d,s}.
\label{38}
\end{equation}
Therefore,
$\mathbf P^{\mathbf w}
(\widehat{\mathbf B},\mathbf X)
=
\left[
p_1^{\mathbf w}(\widehat{\mathbf B},\mathbf X),
\ldots,
p_D^{\mathbf w}(\widehat{\mathbf B},\mathbf X)
\right]^{\mathsf T}.$
% Since bids are nonnegative, $0<\gamma_d^{\mathbf w_P}<1$, $z_{d,s}^{\mathbf w_A} \ge0$, and $\widehat b_{d,s} \ge0$, the payment rule satisfies
% $0
% \le
% p_d^{\mathbf w}
% (\widehat{\mathbf B},\mathbf X)
% \le
% \sum_{s\in\mathcal S}
% z_{d,s}^{\mathbf w_A}
% (\widehat{\mathbf B},\mathbf X)
% \widehat b_{d,s}$.
% In particular, a demand agent with zero total allocation probability incurs zero payment.
Since bids and allocation probabilities are nonnegative and $0<\gamma_d^{\mathbf w_P}<1$, the expected payment satisfies $0
\le
p_d^{\mathbf w}
(\widehat{\mathbf B},\mathbf X)
\le
\sum_{s\in\mathcal S}
z_{d,s}^{\mathbf w_A}
(\widehat{\mathbf B},\mathbf X)
\widehat b_{d,s}$, with zero payment for unallocated demand agents.
The payment parameterization also ensures nonnegative expected utility under truthful reporting. For an arbitrary demand agent $d$ with true valuation vector $\mathbf v_d$, let
$\widehat{\mathbf B}^{\,\mathrm{tr}}
\triangleq
\widehat{\mathbf B}
(\mathbf v_d,\mathbf B_{-d};\mathbf X)$
denote the feasibility-masked bid profile under truthful reporting by
demand agent $d$, whose $d$-th row satisfies $\widehat b^{\,\mathrm{tr}}_{d,s}=\chi_{d,s}v_{d,s}$.
Because every infeasible pair receives zero allocation probability, we can obtain
$\sum_{s\in\mathcal S}
z_{d,s}^{\mathbf w_A}
(\widehat{\mathbf B}^{\,\mathrm{tr}},\mathbf X)
\widehat b^{\,\mathrm{tr}}_{d,s}
=
\sum_{s\in\mathcal S}
z_{d,s}^{\mathbf w_A}
(\widehat{\mathbf B}^{\,\mathrm{tr}},\mathbf X)
v_{d,s}$.
Consequently, when demand agent $d$ reports truthfully, its expected utility is
$u_d^{\mathbf w}
\left(
\mathbf v_d;
\widehat{\mathbf B}^{\,\mathrm{tr}},
\mathbf X
\right)
=
\sum_{s\in\mathcal S}
z_{d,s}^{\mathbf w_A}
(\widehat{\mathbf B}^{\,\mathrm{tr}},\mathbf X)
v_{d,s}
-
p_d^{\mathbf w}
(\widehat{\mathbf B}^{\,\mathrm{tr}},\mathbf X)
\nonumber
=
\left[
1-
\gamma_d^{\mathbf w_P}
(\widehat{\mathbf B}^{\,\mathrm{tr}},\mathbf X)
\right]
\sum_{s\in\mathcal S}
z_{d,s}^{\mathbf w_A}
(\widehat{\mathbf B}^{\,\mathrm{tr}},\mathbf X)
v_{d,s}
\nonumber
\ge 0.$ Therefore, the proposed mechanism satisfies ex-post IR.

\subsection{Regret-Constrained Mechanism Training}
Although the allocation and payment rules enforce allocation feasibility and ex-post IR by construction, they do not directly guarantee DSIC. Therefore, we train the auction mechanism to maximize auction platform revenue subject to empirical ex-post regret constraints for the demand agents, where regret measures the maximum utility gain from unilateral misreporting~\cite{10.1145/3630749}.
For a given valuation profile $\mathbf V$ and auction platform-verified feasibility matrix $\mathbf X$, the truthful feasibility-masked valuation profile and its $d$-th row are
$\widehat{\mathbf V}
\triangleq
\mathbf X\odot\mathbf V,
\widehat{\mathbf v}_d
\triangleq
\boldsymbol{\chi}_d\odot\mathbf v_d$, respectively. 
% The deviation search is conducted in the bounded, normalized report domain used by the mechanism. 
The deviation search for demand agent $d$ is restricted to the admissible report domain
$\mathcal R_d(\mathbf X)
\triangleq
\left\{
\mathbf y\in [0,1]^S \middle|~
y_s=0~\mathrm{if}~ \chi_{d,s}=0 
\right\}$,
where $\mathbf y=[y_1,\ldots,y_s,\ldots,y_S]^{\mathsf{T}}$ denotes an admissible report and $y_s$ is its component associated with supply agent $s$. 
Hence, every coordinate corresponding to an infeasible demand-supply pair remains fixed at zero throughout the deviation search. Let $\widehat{\mathbf V}_{d\leftarrow\mathbf y}$ denote the masked report profile obtained by replacing the $d$-th row of $\widehat{\mathbf V}$ with $\mathbf y^{\mathsf T}$, while keeping the reports of all other demand agents unchanged. The sample-wise ex-post regret of demand agent $d$ is defined as
% \begin{equation}
% \begin{aligned}
% r_d^{\mathbf w}(\mathbf V,\mathbf X)
% =
% \Bigg[
% \max_{\mathbf y\in\mathcal R_d(\mathbf X)}
% &\;
% u_d^{\mathbf w}\!\left(
% \mathbf v_d;
% \widehat{\mathbf V}_{d\leftarrow\mathbf y},
% \mathbf X
% \right)
% \\[-1mm]
% &-
% u_d^{\mathbf w}\!\left(
% \mathbf v_d;
% \widehat{\mathbf V},
% \mathbf X
% \right)
% \Bigg]_{+},
% \end{aligned}
% \label{39}
% \end{equation}
\begin{equation}
r_d^{\mathbf w}(\mathbf V,\mathbf X)
=
\max_{\mathbf y\in\mathcal R_d(\mathbf X)}
u_d^{\mathbf w}\!\left(
\mathbf v_d;
\widehat{\mathbf V}_{d\leftarrow\mathbf y},
\mathbf X
\right)
-
u_d^{\mathbf w}\!\left(
\mathbf v_d;
\widehat{\mathbf V},
\mathbf X
\right),
\label{39}
\end{equation}
% where $[x]_{+}=\max\{x,0\}$.
Only the report submitted by demand agent $d$ varies in the inner maximization. Its true valuation $\mathbf v_d$, the reports of all other demand agents, and the auction platform-verified feasibility matrix $\mathbf X$ remain fixed. Consequently, a strategic valuation report cannot make an infeasible demand--supply pair feasible.
DSIC requires zero ex-post regret for every demand agent at every valuation profile. Since ex-post regret is nonnegative, this condition can be enforced by driving each agent's average regret toward zero.
Consider a sample $\mathcal Q$ of $L$ valuation profiles from $F$ denoted as
$\mathcal Q
=
\left\{
\big(
\mathbf V^{(\ell)},\mathbf X^{(\ell)}
\big)
\right\}_{\ell=1}^{L}$. We define the empirical ex-post regret for demand agent $d$ as
\begin{equation}
\widehat{\operatorname{rgt}}_d(\mathbf w)
=
\frac{1}{L}
\sum_{\ell=1}^{L}
r_d^{\mathbf w}
\left(
\mathbf V^{(\ell)},\mathbf X^{(\ell)}
\right),
\label{40}
\end{equation}
and seek to minimize the empirical loss (i.e., negated revenue) subject to the empirical ex-post regret being zero for all bidders, and the following formulation
\begin{equation}
\begin{aligned}
\min_{\mathbf w}\quad
&-\frac{1}{L}
\sum_{\ell=1}^{L}
\sum_{d=1}^{D}
p_d^{\mathbf w}\!\left(
\widehat{\mathbf V}^{(\ell)},
\mathbf X^{(\ell)}
\right),
\\
\mathrm{s.t.}\quad
&\widehat{\operatorname{rgt}}_d(\mathbf w)= 0,
\qquad
\forall d\in\mathcal D,
\end{aligned}
\label{eq:empirical-regret-constrained-objective}
\end{equation}
where
$\widehat{\mathbf V}^{(\ell)}
=\mathbf X^{(\ell)}\odot\mathbf V^{(\ell)}$.
We use an augmented Lagrangian method to solve the training problem in Eq. \eqref{eq:empirical-regret-constrained-objective} over the space of neural network parameters $\mathbf w$. The Lagrangian function for the optimization problem, augmented with a quadratic penalty term for violating the constraints is~\cite{10.1145/3630749}
\begin{equation}
\begin{aligned}
\mathcal L_{\rho}(\mathbf w,\boldsymbol{\mu})
=
&-\frac{1}{L}
\sum_{\ell=1}^{L}
\sum_{d=1}^{D}
p_d^{\mathbf w}\!\left(
\widehat{\mathbf V}^{(\ell)},
\mathbf X^{(\ell)}
\right)
\\
&+
\sum_{d\in\mathcal D}
\mu_d
\widehat{\operatorname{rgt}}_d(\mathbf w)
+
\frac{\rho}{2}
\sum_{d\in\mathcal D}
\left[
\widehat{\operatorname{rgt}}_d(\mathbf w)
\right]^2,
\end{aligned}
\label{42}
\end{equation}
where $\boldsymbol{\mu} \in \mathbb R^{D}$ is a vector of Lagrange multipliers, and $\rho>0$ is a quadratic-penalty coefficient.
The solver alternates between minimizing the augmented Lagrangian with mechanism parameters and updating the Lagrange multipliers. Specifically, with $\boldsymbol{\mu}^{\mathrm{old}}$ fixed, a gradient-based optimizer approximately solves $\min_{\mathbf w}\mathcal L_{\rho}(\mathbf w,\boldsymbol{\mu}^{\mathrm{old}})$ to obtain $\mathbf w^{\mathrm {new}}$. The multipliers are then updated as
$\mu_d^{\mathrm {new}}
=
\mu_d^{\mathrm {old}}
+
\rho\
\widehat{\operatorname{rgt}}_d(\mathbf w^{\mathrm {new}})$.
We partition the training sample $\mathcal Q$ into minibatches of size $C$ and train over multiple passes, reshuffling the samples between passes. Let $\mathcal Q_{t}
=
\left\{
\big(
\mathbf V^{(\ell)},\mathbf X^{(\ell)}
\big)
\right\}_{\ell=1}^{C}$ denote the minibatch processed at training iteration $t$. Let $\widetilde{\mathrm {rgt}}_d(\mathbf w)$ denote the empirical regret in Eq.  (\ref{40}) computed on minibatch $\mathcal{Q}_t$. With the $\boldsymbol{\mu}^{t}$ fixed, the mechanism parameters are updated using a gradient-based optimizer. The corresponding gradient is
\begin{align}
\nabla_{\mathbf w}\mathcal L_{\rho}
(\mathbf w,\boldsymbol{\mu}^{t})
={}&
-\frac{1}{C}
\sum_{\ell=1}^{C}
\sum_{d\in\mathcal D}
\nabla_{\mathbf w}
p_d^{\mathbf w}
\left(
\widehat{\mathbf V}^{(\ell)},\mathbf X^{(\ell)}
\right)
\nonumber\\
&\hspace{-2.3cm}
+
\frac{1}{C} \sum_{d\in\mathcal D}
\sum_{\ell=1}^{C}
\mu_d^{t}\mathbf g_{\ell,d}
+
\frac{\rho}{C}
\sum_{d\in\mathcal D}
\sum_{\ell=1}^{C}
\widetilde{\operatorname{rgt}}_{d}(\mathbf w)
\mathbf g_{\ell,d},
\label{43}
\end{align}
where $\mathbf g_{\ell,d}=\nabla_{\mathbf w} r_d^{\mathbf w}(\mathbf V,\mathbf X)$. Computing the empirical regret requires approximately solving the inner maximization in Eq. (\ref{39}) for each demand agent. Instead of relying on gradient ascent from a single random initialization, we employ a hybrid multi-start best-misreport search method to obtain a stronger approximation of the utility-maximizing misreport. For each sample $\ell$ and demand agent $d$, we first construct a diverse set of candidate misreports from multiple sources, including previously retained high-utility misreports, low-discrepancy global samples, local perturbations around the truthful report, and representative boundary points of the admissible report domain. All candidates are projected onto $\mathcal R_d(\mathbf X^{(\ell)})$. Starting points are selected based on both utility and report-space diversity. Each starting point is independently
refined by projected Adam ascent \cite{kingma2015adam}.
% Starting points are selected based on both utility and report-space diversity and are then independently refined by Adam ascent.
Specifically, let $\mathbf{y}_{d,m}^{(\ell, k)}$ denote the report at inner iteration $k$ for the $m$-th starting point. The misreport is updated as
\begin{equation}
\begin{aligned}
\mathbf{y}_{d,m}^{(\ell, k+1)}
&=
\Pi_{\mathcal{R}_{d}(\mathbf{X}^{(\ell)})}
\Bigg[
\mathbf{y}_{d,m}^{(\ell,k)}
+\eta\,\mathrm{Adam}_{k}
\Bigg(
\\[-2pt]
&\qquad
\nabla_{\mathbf{y}}
u_{d}^{\mathbf{w}}
\left(
\mathbf{v}_{d}^{(\ell)};
\widehat{\mathbf{V}}_{d\leftarrow\mathbf{y}_{d,m}^{(\ell, k)}}^{(\ell)},
\mathbf{X}^{(\ell)}
\right)
\Bigg)
\Bigg].
\end{aligned}
\label{45}
\end{equation}
where $\eta>0$ is the inner search step size, $\mathrm{Adam}_{k}(\cdot)$ denotes the Adam ascent direction, and $\Pi_{\mathcal{R}_{d}(\mathbf{X}^{(\ell)})}$ projects the updated report back onto the admissible feasibility-masked report set. Therefore, all report coordinates remain within their prescribed bounds, while those corresponding to infeasible demand-supply pairs remain fixed at zero. To further reduce the risk of convergence to poor local maxima, a cross-entropy method (CEM) search~\cite{deboer2005cem} is periodically performed as a derivative-free complement to gradient-based refinement. CEM iteratively samples candidate reports, retains the high-utility samples, and updates its sampling distribution toward promising regions of the report space. The approximate best misreport is selected from the combined candidate set as
\begin{equation}
\widetilde{\mathbf{y}}_d^{(\ell)}\in\arg\max_{\mathbf{y}\in\mathcal{C}_d^{(\ell)}}u_d^\mathbf{w}\left(\mathbf{v}_d^{(\ell)};\widehat{\mathbf{V}}_{d\leftarrow\mathbf{y}}^{(\ell)},\mathbf{X}^{(\ell)}\right),
\label{46}
\end{equation}
where $\mathcal{C}_d^{(\ell)}\subseteq \mathcal R_d(\mathbf X^{^{(\ell)}})$ denote the set of candidate misreports obtained from the multi-start Adam refinement and the complementary CEM search and the $\widetilde{\mathbf{y}}_d^{(\ell)}$ is used to approximate the inner maximum in Eq. (\ref{39}). 
Compared with single-start gradient-based search method, the proposed hybrid multi-start best-misreport search method enlarges the coverage of the admissible report space and combines global exploration with local gradient refinement, thereby providing a more reliable approximation of the worst-case unilateral deviation used in regret-constrained training. The overall training procedure is summarized in Algorithm~\ref{alg}.
\begin{algorithm}[t]
\caption{Regret-Constrained Training of the Feasibility-Oriented Neural Auction}
\label{alg:training}
\footnotesize
\begin{algorithmic}[1]
\Require Training samples $\mathcal Q$, minibatch size $C$, training iterations $T$
\Ensure Trained mechanism parameters $\mathbf w$
\State Initialize $\mathbf w$, $\boldsymbol\mu$, $\rho$, and cached misreports
\For{$t=0,\ldots,T-1$}
    \State Draw $\mathcal Q_t$ and form
    $\widehat{\mathbf V}^{(\ell)}
    =\mathbf X^{(\ell)}\odot\mathbf V^{(\ell)}$
    \State Fix $\mathbf w$ during deviation search
    \For{each sample $\ell$ in $\mathcal Q_t$ and $d\in\mathcal D$}
        \State Hold other demand agents' reports truthful
        \State Generate and project multi-source reports
        onto $\mathcal R_d(\mathbf X^{(\ell)})$
        \State Select high-utility, diverse starting reports
        \State Apply projected Adam ascent via Eq. (\ref{45})
        \State Apply feasible CEM search when scheduled
        \State Form $\mathcal C_d^{(\ell)}$ from screened,
        Adam, and CEM reports
        \State Select $\widetilde{\mathbf y}_d^{(\ell)}$
        via Eq. (\ref{46}), update cache
    \EndFor
    \State Fix selected misreports; evaluate truthful
    and deviated utilities
    \State Compute minibatch revenue from payments in Eq. (\ref{38})
    \State Compute minibatch regrets
    $\widetilde{\mathrm{rgt}}_d(\mathbf w)$
    using Eqs. (\ref{39})--(\ref{40})
    % \If{$t=0$}
    %     \State $\mu_d\gets\mu_d+
    %     \rho\widetilde{\mathrm{rgt}}_d(\mathbf w)$,
    %     $\forall d\in\mathcal D$
    % \EndIf
    \State Update $\mathbf w$ by Adam descent using Eq. (\ref{43})
    \If{multiplier update iteration}
        \State Recompute
        $\widetilde{\mathrm{rgt}}_d(\mathbf w)$
        at updated $\mathbf w$ with fixed misreports
        \State $\mu_d\gets\mu_d+
        \rho\widetilde{\mathrm{rgt}}_d(\mathbf w)$,
        $\forall d\in\mathcal D$
    \EndIf
    \If{penalty update iteration}
        \State Increase $\rho$ according to the update schedule
    \EndIf
\EndFor
\State \Return $\mathbf w$
\end{algorithmic}
\label{alg}
\end{algorithm}

\section{Performance Evaluation}

\subsection{Simulation Setup}
%（1） 实验参数设置。
%（2）Train / Validation / Test 划分
%（3）对比方法
%（4）评价指标
\subsubsection{Parameter setting}
Similar to \cite{10759588}, the key parameters are summarized in Table~\ref{parameter}. The capability requirements of each demand task are independently sampled, with $a_d^{\mathrm{perc}},a_d^{\mathrm{rea}},a_d^{\mathrm{exec}}\sim\mathcal{U}[0.2,0.7]$. For supply agents, the perception capability $c_{s}^{\mathrm{perc}}\in\{0.2,0.4,0.6,0.8,1.0\}$,
%with probabilities $\{0.05,0.15,0.30,0.30,0.20\}$.
the reasoning capability $c_s^{\mathrm{rea}}$ and execution capability $c_s^{\mathrm{exec}}$ are within $[0.5,1]$. 
%to represent heterogeneous outcomes of the platform-side capability evaluations.
% The reasoning and execution capability are independently sampled as $c_s^{\mathrm{rea}},c_s^{\mathrm{exec}}\sim\mathcal{U}[0.5,1]$.
For the proposed auction mechanism, we used samples of $640{,}000$ valuation profiles for training, $2{,}560$ profiles for validation, and $10{,}000$ profiles for testing. Each profile contains a normalized unit-demand valuation matrix and its auction platform-verified feasibility matrix. The allocation and payment subnetworks use two fully connected hidden layers with $100$ units per layer, followed by their respective output layers. 
% We use the hyperbolic tangent activation and Xavier-uniform weight initialization. 
\begin{table}[t]
\centering
\caption{Key Parameters in the Simulation}
\label{parameter}
\scriptsize
\setlength{\tabcolsep}{3.5pt}
\renewcommand{\arraystretch}{1.05}

\begin{tabularx}{\columnwidth}{
>{\raggedright\arraybackslash}p{0.45\columnwidth}
>{\centering\arraybackslash}p{0.18\columnwidth}
>{\centering\arraybackslash}X}
\toprule
\textbf{Parameter} & \textbf{Symbol} & \textbf{Value} \\
\midrule

Total number of input tokens 
& $n_d^{\mathrm{in}}$
& $\mathcal{U}_{\mathbb Z}[1024,4096]$ \\
Total number of output tokens
& $n_d^{\mathrm{out}}$
& $\mathcal{U}_{\mathbb Z}[128,768]$ \\

Average encoding length of each token
& $\beta^{\mathrm{tok}}$
& $16~\mathrm{bits/token}$ \\
% Maximum tolerable computation delay
% & $T_d^{\mathrm{cmp}}$
% & $[0.5,2.0]~\mathrm{s}$ \\
Maximum tolerable uplink transmission delays
& $\tau_d^{\mathrm{up}}$
& $[0.01,0.09]~\mathrm{s}$ \\

Maximum tolerable downlink transmission delays
& $\tau_d^{\mathrm{down}}$
& $[0.015,0.13]~\mathrm{s}$ \\
Transformer layers, model dimension, and Attention dimension
& $L,d^{\mathrm{m}}$,$d^{\mathrm{att}}$
& $30,4096,4096$ \\

Number of attention heads, head and feed-forward dimensions
& $n^{\mathrm{h}},d^{\mathrm{head}},d^{\mathrm{ff}}$
& $32,128,16384$ \\

Bytes per model parameter and KV-cache element
& $b^{\mathrm{w}},b^{\mathrm{KV}}$
& $1,2~\mathrm{bytes}$ \\
% Demand-side perception requirement
% & $a_d^{\mathrm{perc}}$
% & $\{1/5,2/5,3/5,4/5,1\}$ \\
% Demand-side reasoning and execution requirements
% & $a_d^{\mathrm{rea}},a_d^{\mathrm{exec}}$
% & $[0,0.6],[0,0.6]$ \\
%%%%%%%%%%%%%%%%%%%%%%%%%%%%%%%%%
% Number of inference cores and core frequency
% & $N_s^{\mathrm{core}},f_s$
% & $[512,3072],[1.0,3.0]~\mathrm{GHz}$ \\

% FLOPs per cycle per core and computation-utilization factor
% & $\eta_s^{\mathrm{cycle}},Q_s^{\mathrm{comp}}$
% & $[1.6,10],[0.53,0.96]$ \\

% Available memory of supply agent $s$
% & $\mathcal{M}_s^{\mathrm{avail}}$
% & $[6,24]~\mathrm{GiB}$ \\
%%%%%%%%%%%%%%%%%%%%%%%%%%%%%%%%%%%%%
% Uplink and downlink bandwidths
% & $W_{d,s}^{\mathrm{up}},W_{d,s}^{\mathrm{down}}$
% & $[10,32],[2,80]~\mathrm{MHz}$ \\
Uplink bandwidth and downlink bandwidth & $W_{d,s}^{\mathrm{up}},W_{d,s}^{\mathrm{down}}$&[1,10], [1,10] $\mathrm{MHz}$\\

Peak computation rate of supply agent & $C_s^{\mathrm{peak}}$ & $[9,45]~\mathrm{TFLOP/s}$\\

Maximum tolerable computation delay & $T_d^{\mathrm{cmp}}$ & $[1.5,2.5]~\mathrm{s}$\\
Computation availability factor & $Q_s^{comp}$ & $[0.6,1]$\\
%[0.53,0.96]
Total memory capacity of supply agent & $M_s^{\mathrm{tot}}$ & $\{8,16,32\}~\mathrm{GiB}$\\

Memory availability factor & $Q_s^{\mathrm{mem}}$ & $[0.7,1]$\\
%[0.4,0.8
Uplink transmit powers
& $P_d^{\mathrm{up}}$
& $[20,26]~\mathrm{dBm}$ \\

Downlink transmit powers
& $P_s^{\mathrm{down}}$
& $[23,30]~\mathrm{dBm}$ \\

Reference path loss and distance
& $PL_{\mathrm{ref}},\ell_{\mathrm{ref}}$
& $47.8~\mathrm{dB},1~\mathrm{m}$ \\

Path-loss exponent and shadowing
& $\alpha^{\mathrm{PL}},\zeta_{d,s}$
& $3.0,\mathcal{N}(0,3^2)~\mathrm{dB}$ \\
% Small-scale fading power
% & $\omega_{d,s}=|h_{d,s}|^2$
% & $\mathrm{Exp}(1)$ \\

% Receiver noise power
% & $N_0$
% & $-94~\mathrm{dBm}$ \\
% Supply-side perception capability
% & $c_s^{\mathrm{perc}}$
% & $\ell_s^{\mathrm{perc}}/5,\ 
%    \ell_s^{\mathrm{perc}}\in\{1,\ldots,5\}$ \\
% Supply-side reasoning and execution capabilities
% & $c_s^{\mathrm{rea}},c_s^{\mathrm{exec}}$
% & $[0.22,0.78],[0.44,0.82]$ \\

Similarity weight
& $\lambda$
& $0.5$ \\

\bottomrule
\end{tabularx}
\end{table}
The augmented-Lagrangian solver was run for $600{,}000$ minibatch iterations with a minibatch size of $128$. The mechanism parameters $\mathbf w$ were updated once per minibatch using the Adam optimizer with a learning rate of $10^{-3}$. The multiplier of each demand agent was initialized to $\mu_d=5$ and updated once every $100$ minibatches. The quadratic-penalty coefficient was initialized to $\rho=1$ and increased additively by $20$ every $10{,}000$ minibatches.
For the inner misreport optimization, we selected $4$ starting points from the multi-source candidate pool according to utility and report-space diversity. Each starting point was independently refined for $25$ Adam-ascent steps with a learning rate of $0.1$, and the best reports were cached for reuse. As a derivative-free complement, CEM was invoked every $100$ outer iterations with a population of $128$, four search rounds, and $16$ elite samples per round. The approximate best misreport was selected from the candidates returned by the multi-start Adam and CEM searches.
% For each update of $\mathbf w$, the best-response oracle formed its candidate pool using four persistent reports, eight scrambled Sobol reports, four small and four large truth-centered perturbations with standard deviations $0.05$ and $0.20$, respectively, eight boundary reports, and the special reports defined in Section~\ref{sec:regret-constrained-training}. The oracle preselected $12$ candidates and retained $K=4$ utility-and-diversity starts. Each start was then refined for $\Gamma=25$ projected Adam-ascent steps with learning rate $\eta_r=0.1$. The four highest-utility reports were cached and reused as persistent candidates when the same training profile was revisited. We also invoked CEM once every $100$ minibatches, using a population of $128$, four rounds, and $16$ elite samples per round for $32$ profiles in the current minibatch. Its distribution-update weight was $0.7$, with initial standard deviation $0.35$ and standard-deviation floor $0.05$.
% All experiments were implemented in PyTorch~2.5.1 with CUDA~12.1 and conducted on a compute cluster equipped with two NVIDIA RTX~A6000 GPUs and one NVIDIA GeForce RTX~4090 GPU.
\begin{figure}[t]
\centering
\begin{tabular}{@{}cc@{}}
\subfigure[The convergence of training revenue]{%
  \includegraphics[width=0.49\columnwidth]{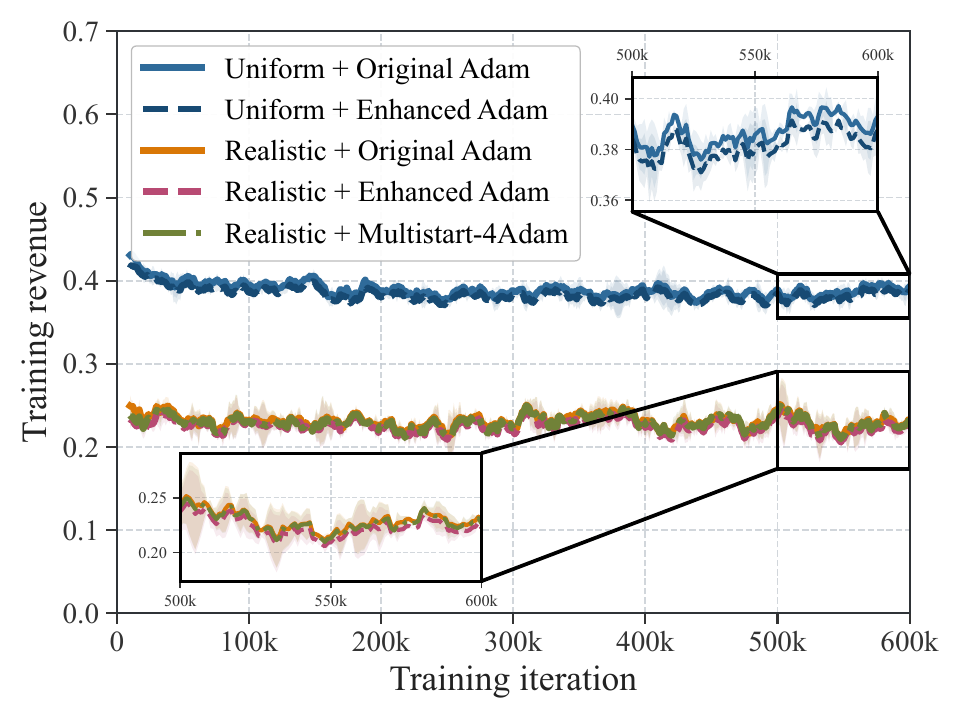}%
  \label{training_revenue_cover}%
} &
\subfigure[The convergence of training regret]{%
  \includegraphics[width=0.49\columnwidth]{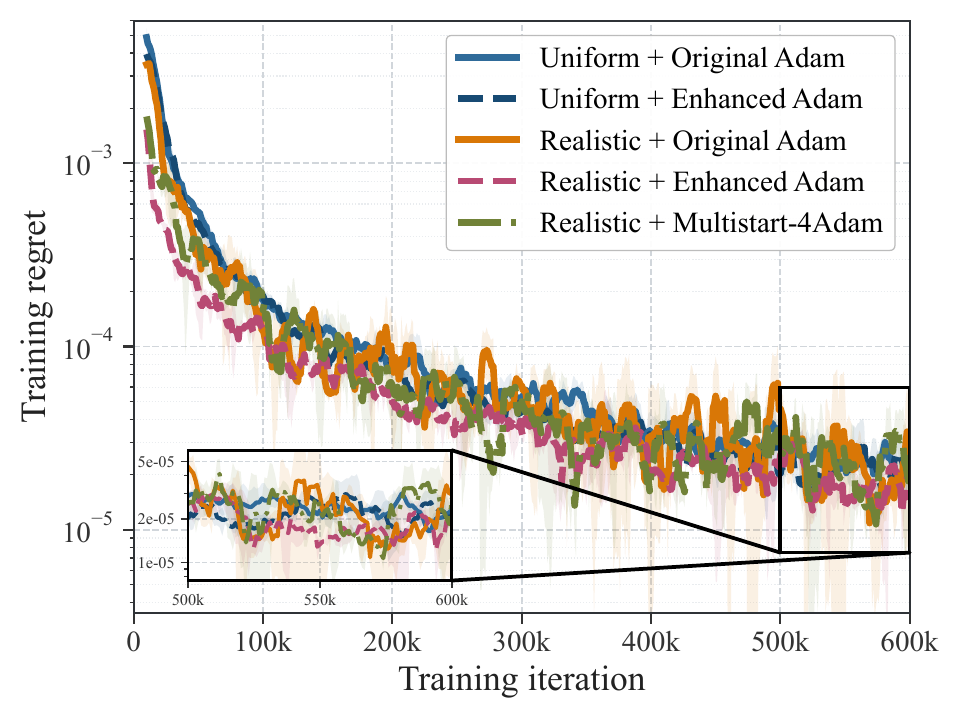}%
  \label{regret_training_cover}%
}
\end{tabular}
\caption{Training convergence of auction platform revenue and empirical regret. (a) training revenue under different baselines. (b) training regret under different baselines. }
\label{training_regret_covergence}
% \vspace{-0.5cm}
\end{figure}

\begin{figure}[t]
\centering
\begin{tabular}{@{}cc@{}}
\subfigure[Mean validation revenue]{%
  \includegraphics[width=0.49\columnwidth]{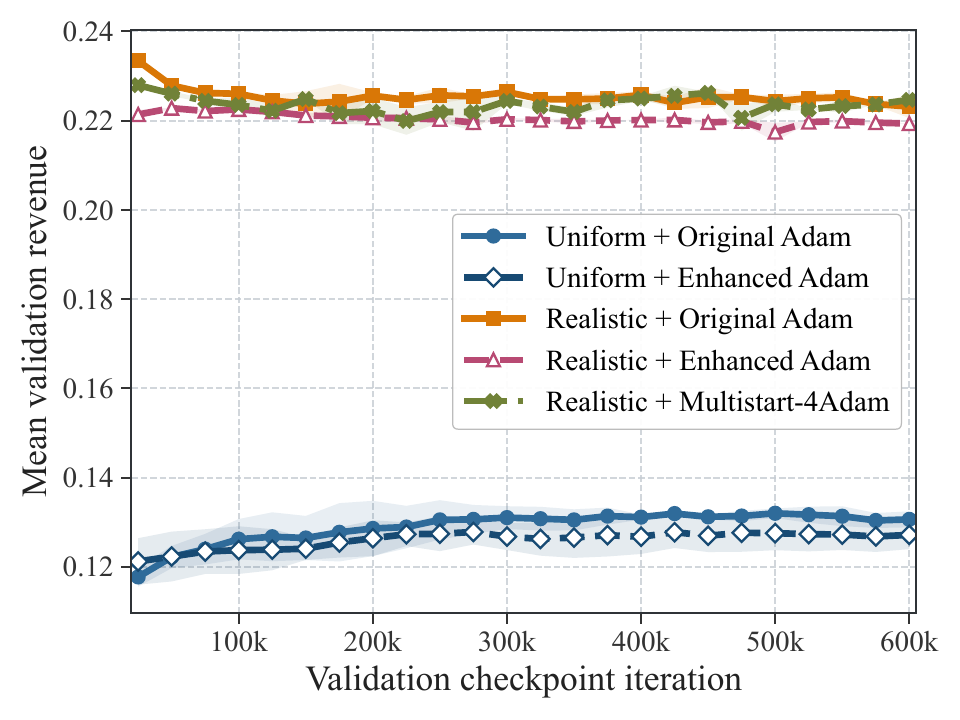}%
  \label{validation_revenue}%
} &
\subfigure[Mean validation regret]{%
  \includegraphics[width=0.49\columnwidth]{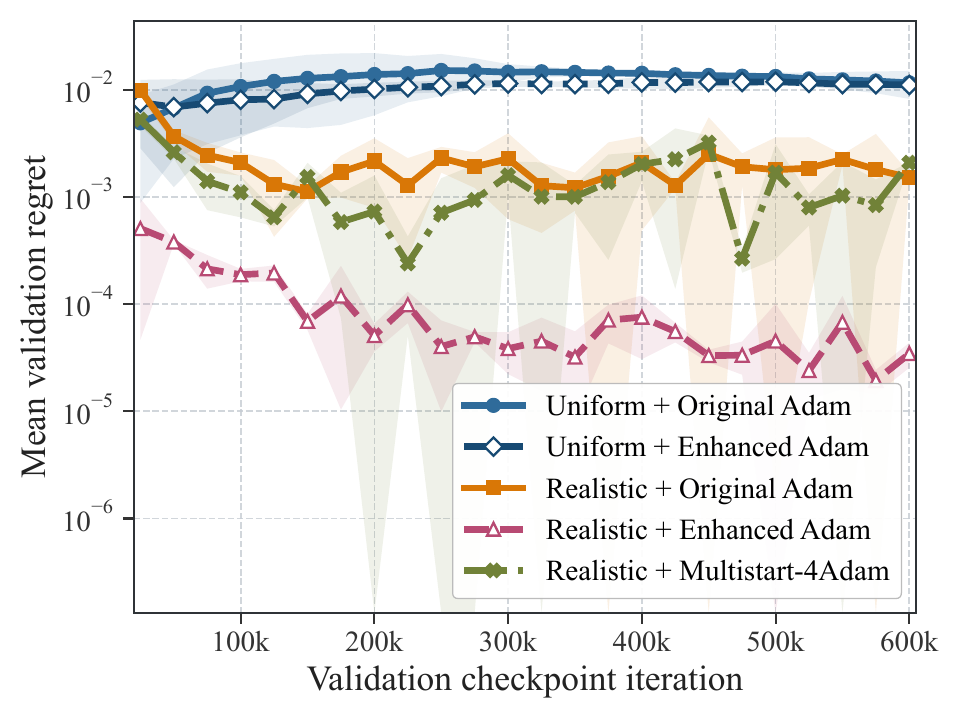}%
  \label{validation_regret}%
}
\end{tabular}
\caption{Validation performance of different methods over training checkpoints. (a) Mean validation revenue. (b) Mean validation regret. }
\label{validation}
% \vspace{-0.5cm}
\end{figure}
\begin{table}[t]
\centering
\caption{Test performance comparison under different valuation-profile modeling and best-misreport search methods.}
\label{table-test}
\renewcommand{\arraystretch}{1.05}
\setlength{\tabcolsep}{3.5pt}
\resizebox{\columnwidth}{!}{%
\begin{tabular}{lccccc}
\toprule
\textbf{Method}
& \textbf{Revenue} $\uparrow$
& \textbf{Regret} $\downarrow$
& \textbf{Regret(95\%)} $\downarrow$
& \textbf{Regret(99\%)} $\downarrow$
& \makecell{\textbf{Max Regret} $\downarrow$} \\
\midrule
\textbf{Uniform+Original Adam} & $0.1346\pm 0.0019$ & $0.0119\pm0.0035$ & $0.0767$ & $0.0930$ & $0.1030$ \\
\midrule
\textbf{Uniform+Enhanced Adam} & $0.1310\pm0.0032$ & $0.0113\pm0.0006$ & $0.0633$ & $0.0711$ & $0.0764$ \\
\midrule
\textbf{Realistic+Original Adam}
& $0.2296\pm0.0025$ & $0.0016\pm0.0003$ & $0.0134$ & $0.0275$ & $0.0626$ \\
\midrule
\textbf{Realistic+Multistart-4 Adam}
& $0.2309\pm0.0002$ & $0.0021\pm 0.000007$ & $0.0123$ & $0.0148$ & $0.0250$ \\
\midrule
\textbf{Realistic+Enhanced Adam}
& $\mathbf{0.2251\pm0.00002}$ & $\mathbf{0.000034\pm0.000009}$ & $\textbf{0.0002}$ & $\textbf{0.0004}$ & $\textbf{0.0021}$ \\
\bottomrule
\end{tabular}%
}
\end{table}

% % 雷达图原本位置
% \begin{figure*}[t]
% \centering
% \begin{tabular}{@{}ccc@{}}
% \subfigure[Case A]{%
%   \includegraphics[width=0.3\textwidth]{figures/representative_supply_demand_radars_panel-a.pdf}%
%   \label{leidatu_a}%
% } &
% \subfigure[Case B]{%
%   \includegraphics[width=0.3\textwidth]{figures/representative_supply_demand_radars_panel-b.pdf}%
%   \label{leidatu_b}%
% } &
% \subfigure[Case C]{%
%   \includegraphics[width=0.3\textwidth]{figures/representative_supply_demand_radars_panel-c.pdf}%
%   \label{leidatu_c}%
% }
% \end{tabular}
% \caption{Resource-capability feasibility and auction results under $1$ demand agent and $2$ supply gents setting. The radar charts compare the demand requirements and supply capabilities in computing resource, uplink resource, downlink resource, memory resource, perception capability, reasoning capability, and execution capability. Panels (a)-(c) represent the cases where both, only one, and neither supply agent is feasible, respectively.}
% \label{leidatu}
% \vspace{-0.4cm}
% % \vspace{-0.5cm}
% \end{figure*}
\subsubsection{Baselines}
We compare five methods to separate the effects of valuation-profile modeling and inner misreport optimization. \emph{Uniform+Original Adam}~\cite{10.1145/3630749} uses i.i.d. valuations from $\mathcal U[0,1]$ and the single-start Adam search of the original RegretNet. \emph{Uniform+Enhanced Adam} replaces the inner search with the proposed hybrid search method. \emph{Realistic+Original Adam} uses the system-model-generated valuation profiles with the original single-start search. \emph{Realistic+Multistart-4 Adam} employs four independent Adam starts without multi-source candidate selection or CEM. \emph{Realistic+Enhanced Adam} represents our proposed method, which combines the system-model-generated valuation profiles with hybrid search method. All five neural auction methods use the same network architecture, initialization, training budget, and outer augmented-Lagrangian configuration. In addition, we introduce a feasibility-aware traditional Vickrey–Clarke–Groves (VCG) auction~\cite{7876802} to isolate the contribution of the proposed neural auction. Using the same valuation profiles and resource-capability feasibility constraints, VCG maximizes social welfare under unit-demand and supply-capacity constraints, with payments determined by the Clarke pivot rule. Unlike revenue-oriented neural auctions, VCG guarantees DSIC and theoretically zero regret under standard assumptions.

\subsection{Performance Analysis}
Figure \ref{training_regret_covergence} shows the training convergence of the five compared methods over 600,000 iterations. As shown in Fig. \ref{training_revenue_cover}, the revenue curves gradually stabilize after the early training stage. The Uniform-based methods converge to approximately 0.384, while the Realistic-based methods stabilize around 0.23. Since these methods are trained under different valuation-profile distributions, the training revenues are not directly comparable. Instead, the results demonstrate that the revenue objective can be stably optimized under each training distribution. Besides, \emph{Realistic + Enhanced Adam} achieves revenue comparable to the other Realistic-based methods, despite using a stronger inner-loop search that imposes tighter regret constraints. This result indicates a favorable revenue-regret tradeoff, with lower regret while maintaining comparable revenue. Figure \ref{regret_training_cover} shows that the training regret of all methods decreases from approximately $10^{-3}$ scale to $10^{-5}$ scale. \emph{Realistic + Enhanced Adam} maintains a low regret level in the later training stage while preserving revenue comparable to the other Realistic-based methods. This indicates that the proposed \emph{Realistic + Enhanced Adam} optimization method can achieve a favorable revenue-regret tradeoff.
% 雷达图
\begin{figure*}[t]
\centering
\begin{tabular}{@{}ccc@{}}
\subfigure[Case A]{%
  \includegraphics[width=0.3\textwidth]{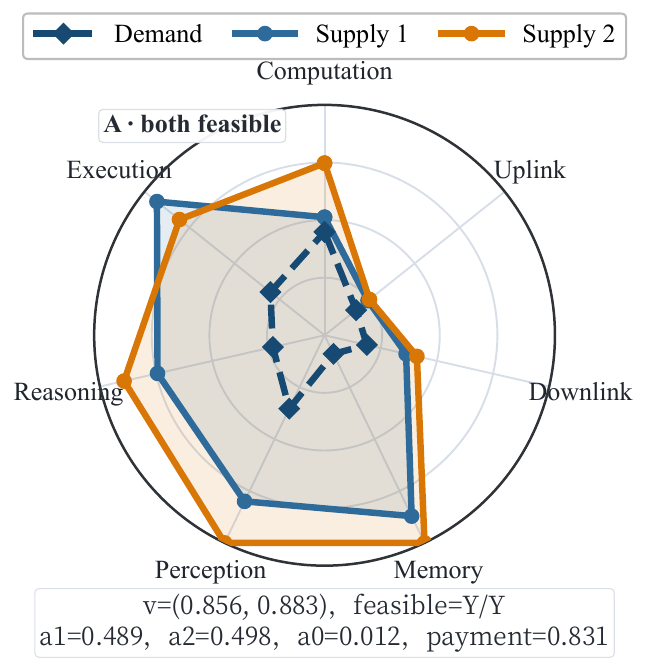}%
  \label{leidatu_a}%
} &
\subfigure[Case B]{%
  \includegraphics[width=0.3\textwidth]{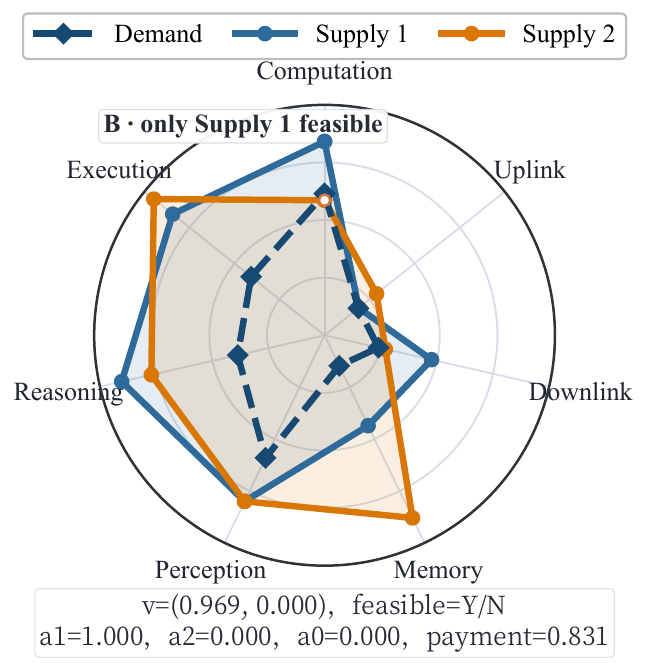}%
  \label{leidatu_b}%
} &
\subfigure[Case C]{%
  \includegraphics[width=0.3\textwidth]{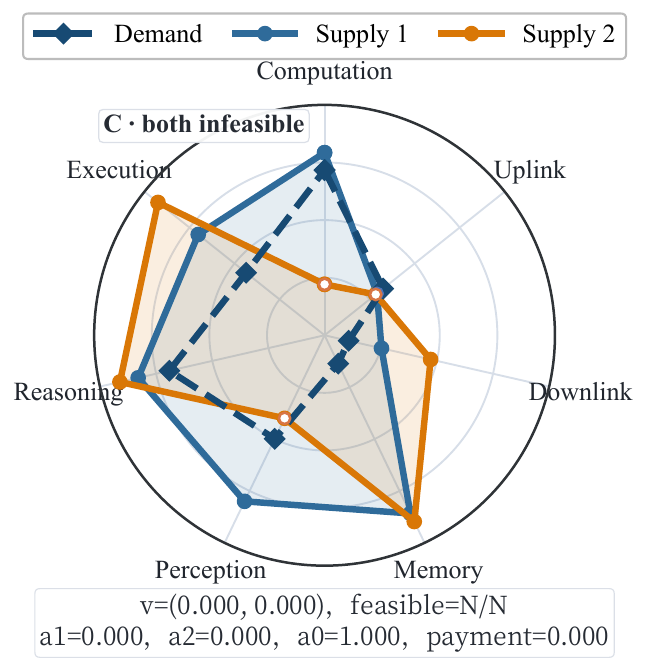}%
  \label{leidatu_c}%
}
\end{tabular}
\caption{Resource-capability feasibility and auction results under $1$ demand agent and $2$ supply agents setting. The radar charts compare the demand requirements and supply capabilities in computing resource, uplink resource, downlink resource, memory resource, perception capability, reasoning capability, and execution capability. Panels (a)-(c) represent the cases where both, only one, and neither supply agent is feasible, respectively.}
\label{leidatu}
\vspace{-0.4cm}
% \vspace{-0.5cm}
\end{figure*}

Figure \ref{validation} evaluates the intermediate checkpoints every 25,000 iterations during training process on the same fixed realistic validation set. All methods are evaluated using the same deviation-search procedure, enabling a direct comparison of the learned mechanisms. 
As shown in Fig. \ref{validation_revenue}, \emph{Realistic+Enhanced Adam} achieves a validation revenue of approximately 0.22, slightly lower than but comparable to \emph{Realistic+Original Adam} and \emph{Realistic+Multistart-4 Adam}. This small revenue reduction is consistent with the stronger misreport search used during training, which exposes more profitable deviations and imposes tighter regret constraints on the learned mechanism. Consequently, the auction mechanism may trade a small amount of revenue for improved incentive compatibility.
Compared with \emph{Uniform+Original Adam} and \emph{Uniform+Enhanced Adam} methods, the proposed method improves the validation revenue by approximately 67.2\% and 72.4\%, respectively. This improvement indicates that training with uniformly sampled valuations does not adequately capture the valuation characteristics of the considered IoA scenario, leading to a distribution mismatch during validation. Therefore, incorporating the system-generated realistic valuation distribution is necessary to learn a mechanism that better adapts to the target market environment. Figure \ref{validation_regret} further shows the advantage of the proposed method in incentive compatibility. \emph{Realistic+Enhanced Adam} achieves a validation regret of approximately $3\times10^{-5}$ at the final checkpoint, compared with $1.5\times10^{-3}$ and $1.4\times10^{-3}$ for \emph{Realistic+Original Adam} and \emph{Realistic+Multistart-4 Adam}, corresponding to reductions of approximately $98\%$ and $97.9\%$, respectively. The Uniform-based methods remain at approximately the $10^{-2}$ level. Since all methods use the same deviation-search procedure during validation, these results confirm that the proposed enhanced misreport search method leads to a mechanism with substantially stronger approximate DSIC while preserving comparable revenue.

\begin{figure}[t]
\centering
\begin{tabular}{@{}cc@{}}
\subfigure[Revenue]{%
  \includegraphics[width=0.3\columnwidth]{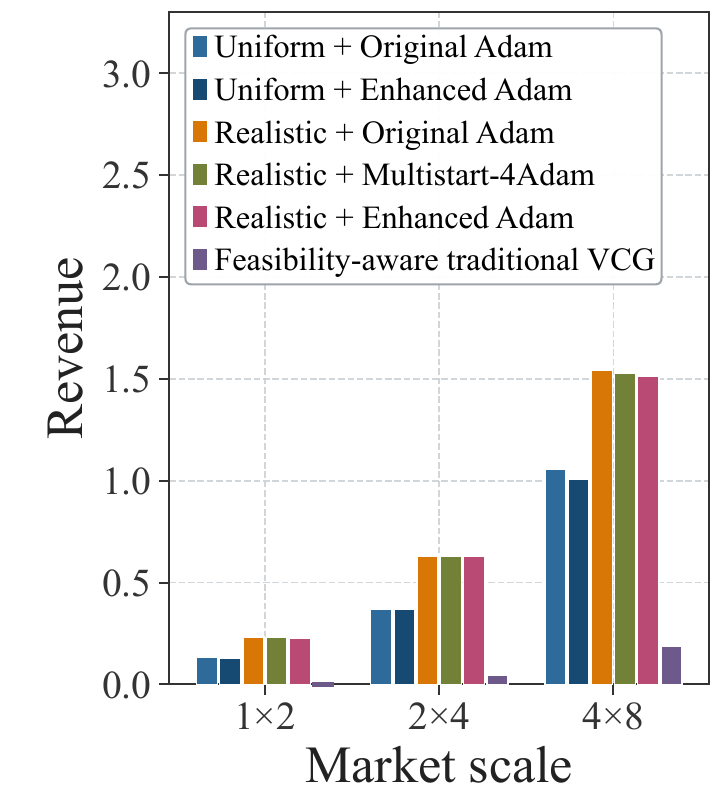}%
  \label{scale_revenue}%
} &
\subfigure[Social Welfare]{%
  \includegraphics[width=0.3\columnwidth]{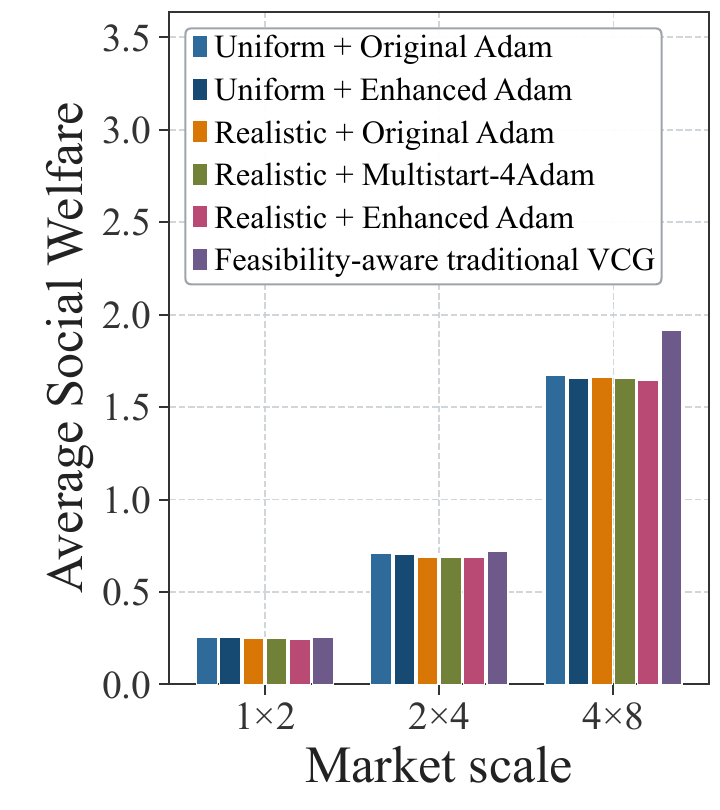}%
  \label{socialwelfare}%
} 
\subfigure[Regret]{%
  \includegraphics[width=0.3\columnwidth]{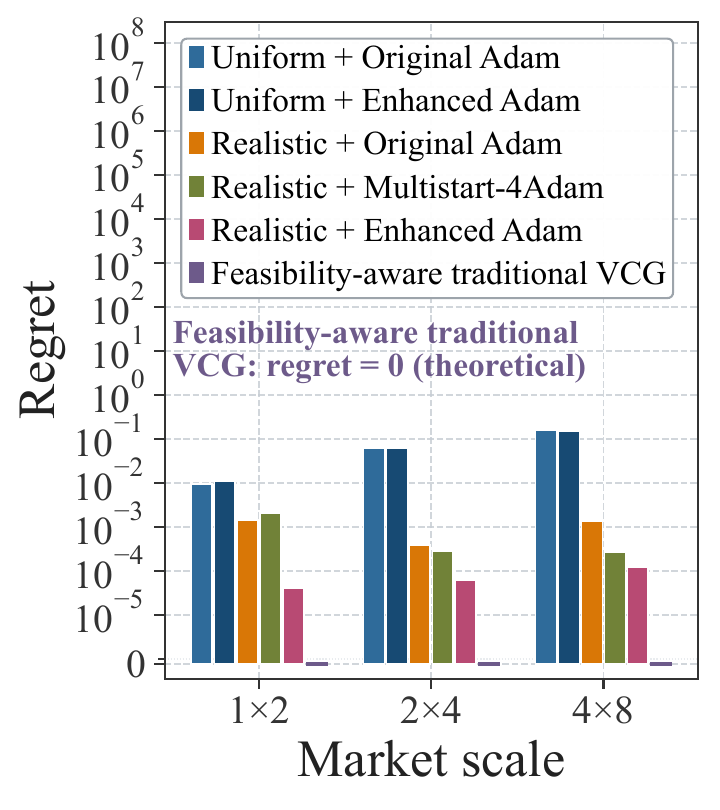}%
  \label{scale_regret}%
}
\end{tabular}
\caption{Performance comparison of different auction mechanisms under different IoA market scales. The market scale $D\times S$ denotes the numbers of demand and supply agents, respectively. (a) Auction platform revenue. (b) Average social welfare. (c) Empirical regret.}
\label{market_scales}
\vspace{-0.2cm}
\end{figure}
Table \ref{table-test} reports the final performance on the common realistic test set. \emph{Realistic+Enhanced Adam} achieves a revenue of $0.2251$, substantially higher than those of the two Uniform-based methods, while remaining only $2.0\%$ and $2.5\%$ lower than \emph{Realistic+Original Adam} and \emph{Realistic+Multistart-4 Adam}, respectively. Its mean regret is only $3.4\times10^{-5}$, representing reductions of $97.9\%$ and $98.4\%$ compared with the two Realistic-based baselines. Moreover, $95\%$ and $99\%$ of the test valuation profiles have regret values no greater than $0.0002$ and $0.0004$, respectively, while the maximum regret is only $0.0021$. These results demonstrate that the proposed method simultaneously achieves higher revenue and substantially lower regret than the Uniform-based methods, while achieving stronger approximate DSIC than the Realistic-based methods with only a marginal reduction in revenue.
% significantly improves incentive compatibility with only a limited revenue loss.
Figure \ref{leidatu} illustrates the learned allocation behavior of the proposed auction under three representative feasibility conditions in the setting of 1 demand agent and 2 supply agent. In Fig. \ref{leidatu_a}, both supply agents satisfy the task requirements. Given valuations of 0.856 and 0.883, the auction mechanism assigns allocation probabilities of 0.489 and 0.498 to supply agent 1 and supply agent 2, respectively, with a no-allocation probability of 0.012. Under truthful reporting, the expected allocated value is 0.858. With an expected payment of 0.831, the resulting expected utility is 0.027, which is non-negative. In Fig. \ref{leidatu_b}, only supply agent 1 is feasible, and the auction mechanism assigns it an allocation probability of 1 while excluding the infeasible supply agent 2. With a valuation of 0.969 and a payment of 0.831, the resulting utility is 0.138. In Fig. \ref{leidatu_c}, neither supply agent is feasible, resulting in a no-allocation probability of 1 and zero payment. Therefore, the three cases show that the learned auction mechanism respects pairwise Resource-capability feasibility and obtains non-negative utilities for truthful demand agents, consistent with the ex-post IR requirement.
% Figure \ref{market_scales} evaluates the performance under market scales of $1\times2$, $2\times4$, and $4\times8$. As shown in Figure \ref{scale_revenue}, the revenue of \emph{Realistic+Enhanced Adam} increases as the market expands, remaining close to the other Realistic-based methods and consistently higher than the Uniform-based methods. Figure \ref{scale_regret} shows that the proposed method achieves the lowest regret at all evaluated market scales, with values of approximately $4\times10^{-5}$, $6\times10^{-5}$, and $1.2\times10^{-4}$, respectively. In contrast, the regret of the uniform-based methods increases with market size. These results indicate that the proposed enhanced misreport search method maintains lower regret while preserving competitive revenue as the market scales up.
\begin{figure*}[t]
\centering
\begin{tabular}{@{}ccc@{}}
\subfigure[Matching rate]{%
  \includegraphics[width=0.3\textwidth]{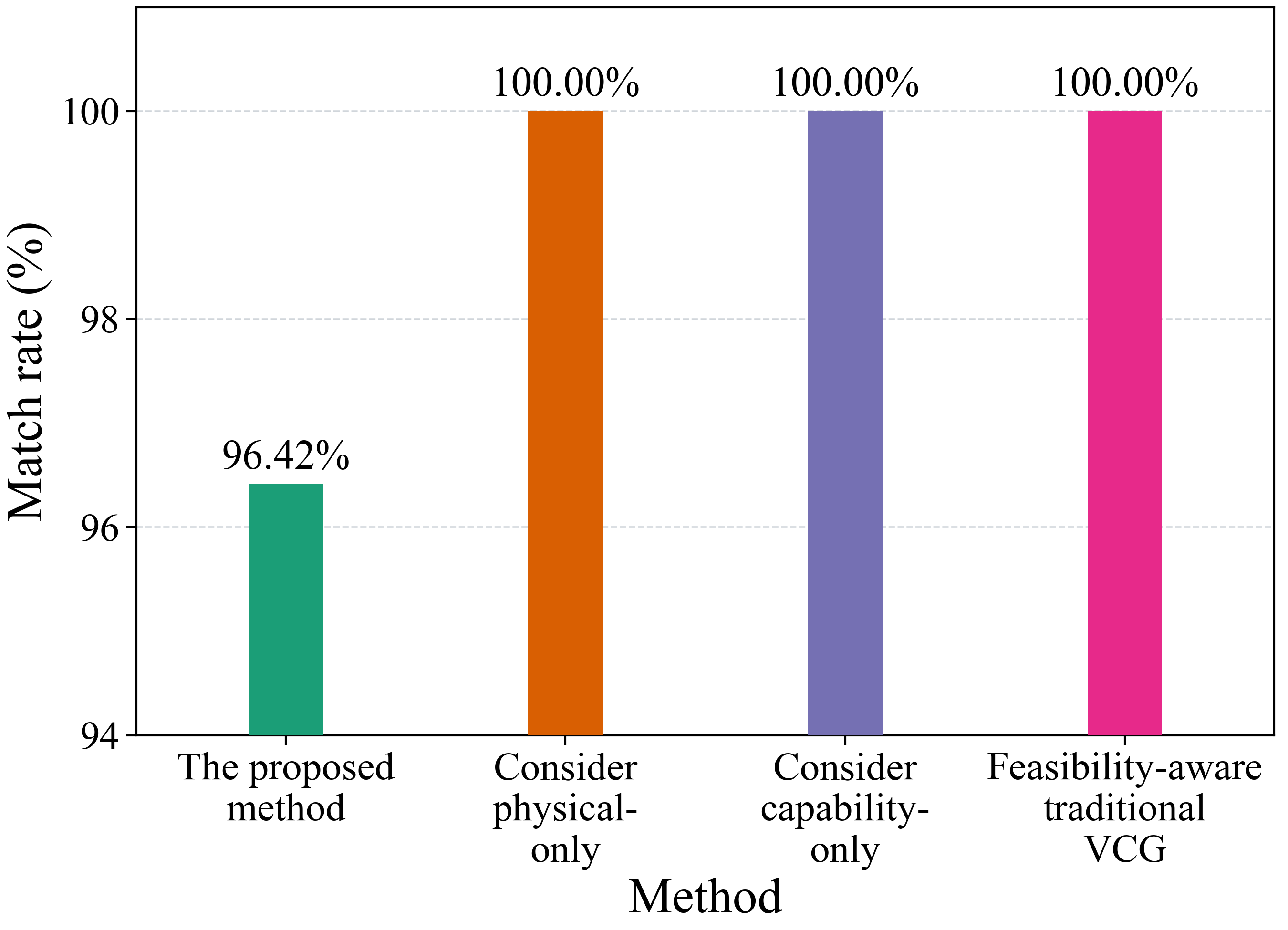}%
  \label{demo-1}%
} &
\subfigure[Conditional task success rate]{%
  \includegraphics[width=0.3\textwidth]{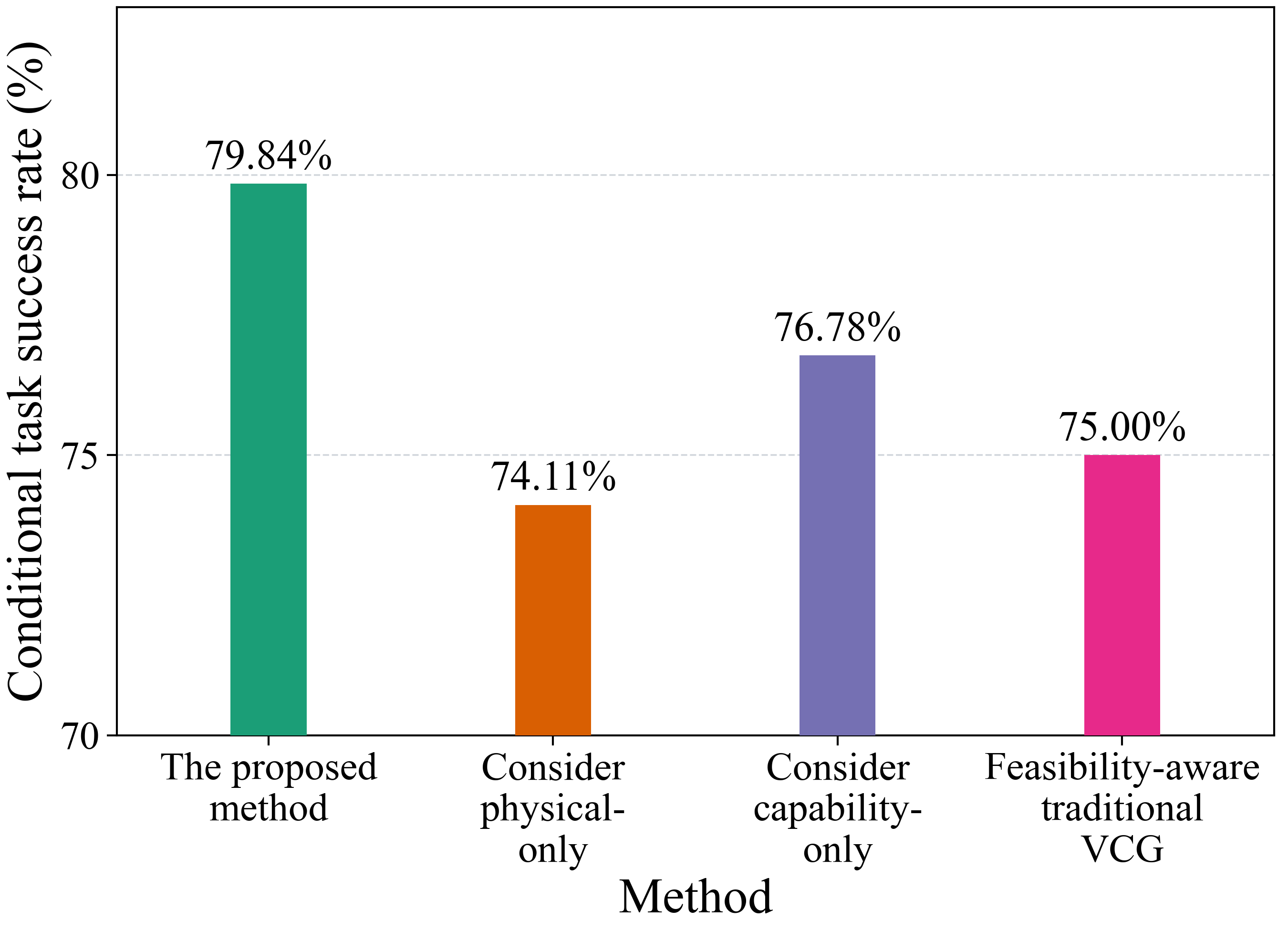}%
  \label{demo-2}%
} &
\subfigure[End-to-end success rate]{%
  \includegraphics[width=0.3\textwidth]{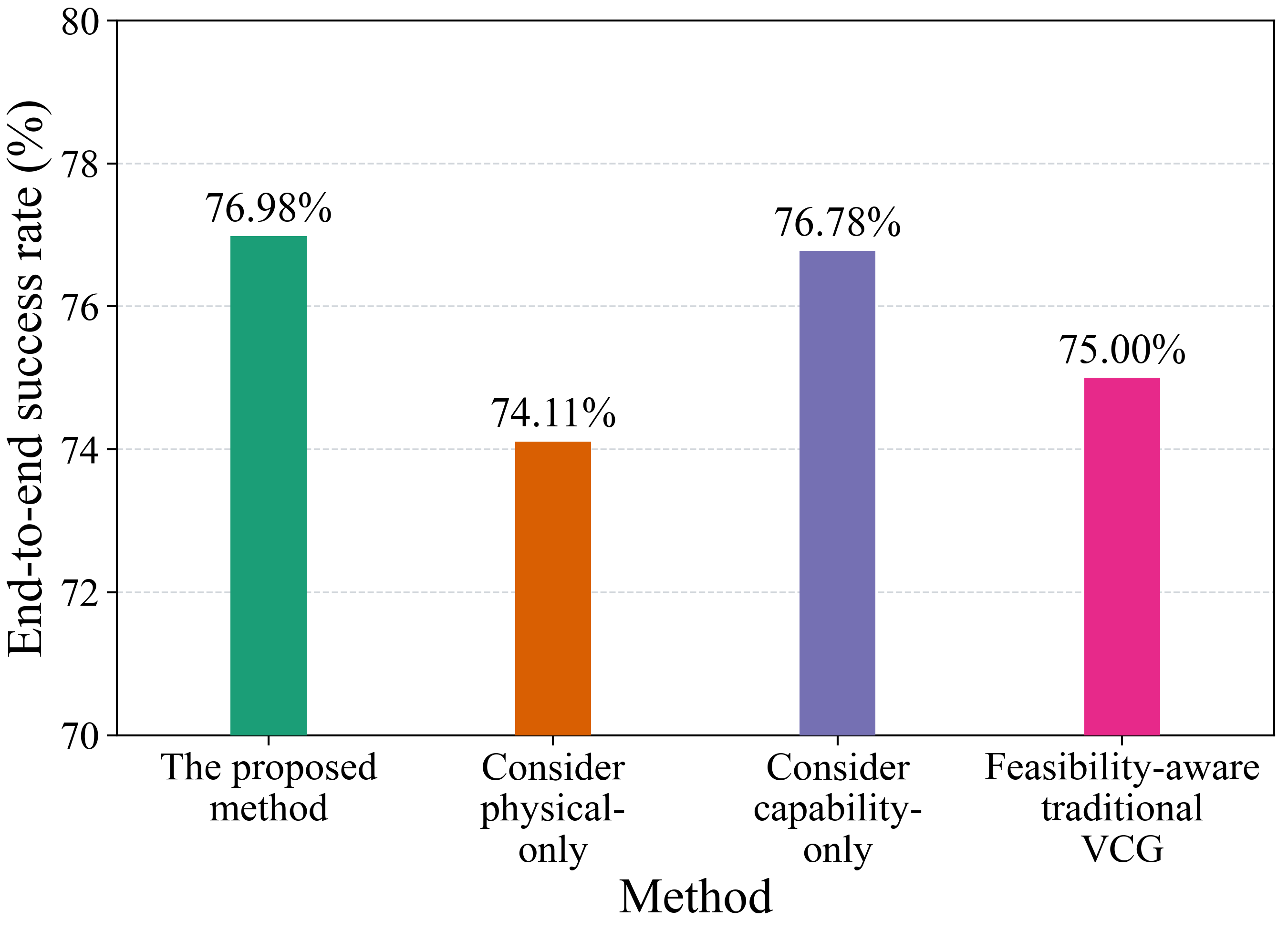}%
  \label{demo-3}%
}
\end{tabular}
\caption{Downstream task performance of different allocation methods in the vehicular driving-assistance demo. (a) Matching rate. (b) Conditional task success rate among matched tasks. (c) End-to-end task success rate over all submitted tasks.}
\label{demo}
% \vspace{-7pt}
\vspace{-0.4cm}
\end{figure*}

Figure \ref{market_scales} compares the performance of different auction mechanisms under three market scales, namely $1\times2$, $2\times4$, and $4\times8$, in terms of platform revenue, social welfare, and empirical regret. As shown in Fig. \ref{scale_revenue}, the revenue of all neural auctions generally increases with market scale, while the Realistic-based methods consistently outperform the Uniform-based methods. In contrast, the \emph{feasibility-aware traditional VCG} mechanism generates substantially lower revenue, particularly in the $1\times2$ setting, where its revenue is zero due to the absence of competition among demand agents. This difference arises because VCG maximizes social welfare rather than platform revenue, whereas the proposed neural auction optimizes expected auction platform revenue. Social welfare is calculated as the total valuation of allocated demand–supply pairs, using allocation probabilities for neural auctions and deterministic assignments for VCG, averaged over the same test valuation profiles. Figure \ref{socialwelfare} shows that VCG achieves the highest social welfare, consistent with its social welfare-maximizing allocation rule. Although the proposed method incurs some social welfare loss due to its revenue-oriented objective, it retains 97.1\% of the social welfare achieved by VCG in the $1\times2$ setting. 
% The social welfare gap becomes more pronounced at larger market scales, potentially due to more complex allocation interactions that widen the difference between revenue-oriented and social welfare-maximizing allocation decisions. 
Figure \ref{scale_regret} shows that VCG achieves theoretically zero regret due to its DSIC property. Among the five neural auctions, the proposed \emph{Realistic+Enhanced Adam} consistently achieves the lowest empirical regret across all market scales while maintaining revenue comparable to the other Realistic-based methods. These results indicate that the proposed neural auction provides a revenue-oriented alternative to social welfare-maximizing VCG by learning feasibility-aware randomized allocation and payment rules while ensuring ex-post IR and maintaining low empirical regret.

To evaluate the impact of the proposed framework on downstream task performance, we conduct a self-driving vehicle traffic decision demo using 100 real-world road scenes selected from nuReasoning~\cite{huang2026nureasoning} and BDD-OIA~\cite{xu2020bddoia}. Based on supplementary visual annotations and predefined driving-control rules, the scenes are organized into four task categories covering straight-ahead driving, multi-view perception, left-turn reasoning, and right-turn control, with 25 tasks in each category. The experiment consists of 50 allocation rounds, each involving two demand agents and four supply agents with heterogeneous model capabilities and physical resources.
% Each task follows a sequential perception–reasoning–execution process, where YOLO and Qwen3-VL-2B/8B~\cite{bai2025qwen3vl} are employed for visual perception, Qwen models of different sizes perform reasoning and tool invocation, and simulated vehicle-control tools execute the resulting decisions. 
In the simulated demo, the demand agent (i.e., vehicle agent) sends a traffic decision request together with visual data to the selected supply agent (i.e., RSU agent). Road images selected from the datasets serve as the vehicle's onboard-camera observations. Each RSU agent is equipped with pre-deployed AI models and task-response tools, with model configurations differing across RSU agents. Specifically, these configurations include YOLO and Qwen3-VL-2B/8B~\cite{bai2025qwen3vl} for visual perception and Qwen models of different sizes for traffic reasoning and tool invocation, resulting in heterogeneous perception, reasoning, and execution capabilities. Upon receiving the request, the selected RSU agent analyzes the visual data, determines an appropriate driving recommendation, and invokes the corresponding task-response tools to generate a structured response. The resulting recommendation, such as STOP or PROCEED, is then returned to the vehicle.
Agent capabilities are assessed through independent calibration tasks, while physical feasibility is determined by simulated resource availability. The proposed method employs the trained neural auction model for resource-capability-aware allocation, whereas \emph{Consider physical-only} baseline and \emph{Consider capability-only} baseline generate assignments based solely on physical resource and agent capability constraints, respectively. The \emph{Feasibility-aware traditional VCG} baseline maximizes social welfare under joint resource-capability feasibility constraints. 
Task success is evaluated based on correct and valid perception and reasoning results, successful tool execution, and satisfaction of physical resource requirements, which ensures deadline compliance under the latency model in Eq.   (\ref{phy_feasibility}).
% Task success is evaluated based on the correctness of task-relevant perception and reasoning, successful tool execution, and satisfaction of physical resource requirements.
Figure \ref{demo} compares the downstream task performance of the proposed method with three baselines. As shown in Fig. \ref{demo-1}, the proposed method achieves a matching rate of 96.42\%, slightly lower than the 100\% achieved by all three baselines. However, Fig. \ref{demo-2} shows that the proposed method achieves the highest conditional task success rate of 79.84\%, compared with 74.11\%, 76.78\%, and 75.00\% for the \emph{Consider physical-only}, \emph{Consider capability-only}, and \emph{feasibility-aware traditional VCG} baselines, respectively. The \emph{Consider physical-only} and \emph{Consider capability-only} methods may assign tasks to supply agents lacking the required intelligent capabilities or physical resources, respectively. In contrast, both the proposed method and VCG enforce joint resource-capability feasibility. However, the proposed neural auction maximizes expected platform revenue, whereas VCG maximizes social welfare. Since neither method directly optimizes downstream task success, their different allocation decisions may lead to different realized success rates. Moreover, satisfying resource-capability feasibility does not necessarily guarantee successful task execution. As shown in Fig. \ref{demo-3}, the proposed method achieves the highest end-to-end task success rate of 76.98\%, exceeding all the baselines. These results indicate that a higher matching rate does not necessarily yield better task completion, highlighting the effectiveness of the proposed method in the considered vehicular driving-assistance scenario.

% a conditional task success rate of 83.94\%, exceeding \emph{Consider physical-only} and \emph{Consider capability-only} baselines by 9.83\% and 4.27\%, respectively. \emph{Consider physical-only} method may assign tasks to supply agents lacking the required intelligent capabilities, while \emph{Consider capability-only} method may select supply agents that cannot satisfy the physical resource requirements. By jointly considering both conditions, the proposed framework excludes such infeasible demand–supply pairs and improves the success rate among matched tasks. Consequently, as shown in Figure\ref{demo-3}, the proposed method achieves the highest end-to-end task success rate of 80.60\%, compared with 74.11\% and 79.67\% for the two baselines, respectively. These results indicate that a higher matching rate does not necessarily lead to better task completion. Under the considered intelligent driving-task decision demo, the proposed framework achieves more effective task allocation by jointly accounting for physical resources and agent capabilities.

\section{Conclusion}
In this paper, we proposed a resource-capability-aware task allocation framework for heterogeneous IoA, jointly characterizing communication, computation, and memory resources together with perception, reasoning, and execution capabilities. We developed a feasibility-oriented neural unit-demand auction that incorporates auction platform-verified resource-capability feasibility into randomized allocation and payment learning. To improve regret estimation during training, we further designed a hybrid multi-start best-misreport search combining diverse initialization, gradient-based refinement, and derivative-free exploration. Experiments on a common realistic test set showed that the proposed method substantially reduced empirical regret while maintaining competitive revenue. Evaluations across different market scales further demonstrated its effectiveness in balancing revenue and empirical incentive compatibility.
These results highlight the value of jointly accounting for physical resources and intelligent capabilities for task allocation in IoA scenarios. Future work will explore mixed-timescale IoA scenarios with dynamic wireless channels and resource availability, as well as practical deployment and end-to-end latency evaluation.
% Future work will investigate mixed-timescale IoA scenarios with fast-varying wireless channels and slow-varying resource availability, exploring trade-offs among short-term task reliability, long-term auction revenue, and resource utilization. We will also consider practical deployment and end-to-end latency evaluation of the proposed framework.

% \bibliographystyle{IEEEtran}

\bibliographystyle{IEEEtran}
\bibliography{main}

\begin{thebibliography}{10}
\providecommand{\url}[1]{#1}
\csname url@samestyle\endcsname
\providecommand{\newblock}{\relax}
\providecommand{\bibinfo}[2]{#2}
\providecommand{\BIBentrySTDinterwordspacing}{\spaceskip=0pt\relax}
\providecommand{\BIBentryALTinterwordstretchfactor}{4}
\providecommand{\BIBentryALTinterwordspacing}{\spaceskip=\fontdimen2\font plus
\BIBentryALTinterwordstretchfactor\fontdimen3\font minus \fontdimen4\font\relax}
\providecommand{\BIBforeignlanguage}[2]{{%
\expandafter\ifx\csname l@#1\endcsname\relax
\typeout{** WARNING: IEEEtran.bst: No hyphenation pattern has been}%
\typeout{** loaded for the language `#1'. Using the pattern for}%
\typeout{** the default language instead.}%
\else
\language=\csname l@#1\endcsname
\fi
#2}}
\providecommand{\BIBdecl}{\relax}
\BIBdecl

\bibitem{11207716}
Y.~Wang, S.~Guo, Y.~Pan, Z.~Su, F.~Chen, T.~H. Luan, P.~Li, J.~Kang, and D.~Niyato, ``Internet of agents: Fundamentals, applications, and challenges,'' \emph{IEEE Transactions on Cognitive Communications and Networking}, vol.~12, pp. 4476--4501, 2026.

\bibitem{10909637}
L.~He, L.~Fan, X.~Lei, P.~Fan, A.~Nallanathan, and G.~K. Karagiannidis, ``The road toward general edge intelligence: Standing on the shoulders of foundation models,'' \emph{IEEE Communications Magazine}, vol.~63, no.~9, pp. 164--170, 2025.

\bibitem{10.1145/3706418}
M.~Xu, D.~Cai, W.~Yin, S.~Wang, X.~Jin, and X.~Liu, ``Resource-efficient algorithms and systems of foundation models: A survey,'' \emph{ACM Comput. Surv.}, vol.~57, no.~5, Jan. 2025.

\bibitem{11427326}
S.~Guo, Y.~Wang, Z.~Su, Y.~Pan, Q.~Hu, and T.~H. Luan, ``Agent discovery in internet of agents: Challenges and solutions,'' \emph{IEEE Network}, pp. 1--9, 2026.

\bibitem{11627952}
Z.~Yu, D.~Gao, L.~Lu, Z.~Li, T.~Zheng, X.~Shang, W.~Zhang, and H.~Zhang, ``Joint scheduling of computing and network resources for the internet of agents: A multi-head attention and diffusion-aided drl method,'' \emph{IEEE Transactions on Cognitive Communications and Networking}, vol.~12, pp. 11\,032--11\,046, 2026.

\bibitem{10876797}
Z.~Nan, Y.~Han, J.~Yan, S.~Zhou, and Z.~Niu, ``Robust task offloading and resource allocation under imperfect computing capacity information in edge intelligence systems,'' \emph{IEEE Transactions on Mobile Computing}, vol.~24, no.~7, pp. 6154--6167, 2025.

\bibitem{10266785}
X.~Wang, D.~Wu, X.~Wang, R.~Zeng, L.~Ma, and R.~Yu, ``Truthful auction-based resource allocation mechanisms with flexible task offloading in mobile edge computing,'' \emph{IEEE Transactions on Mobile Computing}, vol.~23, no.~5, pp. 6377--6391, 2024.

\bibitem{11659573}
Y.~Zhong, Y.~Tong, J.~Kang, M.~Dai, H.-N. Dai, J.~Tang, Z.~Su, and D.~I. Kim, ``Hybrid stackelberg game and diffusion-based auction for two-tier agentic ai task offloading in internet of agents,'' \emph{IEEE Internet of Things Journal}, pp. 1--1, 2026.

\bibitem{9629303}
J.~S. Ng, W.~Y.~B. Lim, Z.~Xiong, D.~Niyato, C.~Leung, and C.~Miao, ``A double auction mechanism for resource allocation in coded vehicular edge computing,'' \emph{IEEE Transactions on Vehicular Technology}, vol.~71, no.~2, pp. 1832--1845, 2022.

\bibitem{10.1145/3630749}
P.~D{\"u}tting, Z.~Feng, H.~Narasimhan, D.~C. Parkes, and S.~S. Ravindranath, ``Optimal auctions through deep learning: Advances in differentiable economics,'' \emph{J. ACM}, vol.~71, no.~1, Feb. 2024.

\bibitem{you2026bridging}
S.~You, Z.~Zhuang, H.~Wu, K.~Wang, and Z.~Wang, ``Bridging the gap between estimated and true regret in deep learning-based auction mechanisms,'' in \emph{Proceedings of the 25th International Conference on Autonomous Agents and Multiagent Systems (AAMAS)}, 2026, pp. 3389--3391.

\bibitem{NEURIPS2022_e0c07bb7}
D.~Ivanov, I.~Safiulin, I.~Filippov, and K.~Balabaeva, ``Optimal-er auctions through attention,'' in \emph{Advances in Neural Information Processing Systems}, vol.~35.\hskip 1em plus 0.5em minus 0.4em\relax Curran Associates, Inc., 2022, pp. 34\,734--34\,747.

\bibitem{deboer2005cem}
P.-T. de~Boer, D.~P. Kroese, S.~Mannor, and R.~Y. Rubinstein, ``A tutorial on the cross-entropy method,'' \emph{Annals of Operations Research}, vol. 134, no.~1, pp. 19--67, 2005.

\bibitem{10811956}
B.~Li, T.~Liu, W.~Wang, C.~Zhao, and S.~Wang, ``Agent-as-a-service: An ai-native edge computing framework for 6g networks,'' \emph{IEEE Network}, vol.~39, no.~2, pp. 44--51, 2025.

\bibitem{11454696}
J.~Zheng, T.~H. Luan, G.~Li, H.~Peng, N.~Cheng, and X.~Shen, ``Networking intelligent agents at scale: The vision of internet of agents,'' \emph{IEEE Network}, pp. 1--9, 2026.

\bibitem{10817497}
C.~Zhang, Q.~He, F.~Li, and K.~Yu, ``Intelligent task offloading and resource allocation in knowledge defined edge computing networks,'' \emph{IEEE Transactions on Mobile Computing}, vol.~24, no.~5, pp. 4312--4325, 2025.

\bibitem{10972066}
J.~Wu, X.~Zhuang, M.~Tang, and L.~Gao, ``Qoe-aware offloading and resource allocation for mec-empowered aigc services,'' \emph{IEEE Transactions on Mobile Computing}, vol.~24, no.~10, pp. 9664--9682, 2025.

\bibitem{10608164}
Y.~Tong, J.~Chen, M.~Xu, J.~Kang, Z.~Xiong, D.~Niyato, C.~Yuen, and Z.~Han, ``Multi-attribute auction-based resource allocation for twins migration in vehicular metaverses: A gpt-based drl approach,'' \emph{IEEE Transactions on Cognitive Communications and Networking}, vol.~11, no.~1, pp. 638--654, 2025.

\bibitem{ZHANG2026132355}
Y.~Zhang, J.~Zhu, Y.~Zhang, M.~Liang, X.~Li, and X.~Lu, ``A context and preference-aware neural network for auction design,'' \emph{Neurocomputing}, vol. 667, p. 132355, 2026.

\bibitem{azevedo2021unified}
H.~Azevedo-Sa, X.~J. Yang, L.~P. Robert, and D.~M. Tilbury, ``A unified bi-directional model for natural and artificial trust in human--robot collaboration,'' \emph{IEEE robotics and automation letters}, vol.~6, no.~3, pp. 5913--5920, 2021.

\bibitem{9398576}
H.~Xie, Z.~Qin, G.~Y. Li, and B.-H. Juang, ``Deep learning enabled semantic communication systems,'' \emph{IEEE Transactions on Signal Processing}, vol.~69, pp. 2663--2675, 2021.

\bibitem{10759588}
X.~Zhang, J.~Nie, Y.~Huang, G.~Xie, Z.~Xiong, J.~Liu, D.~Niyato, and X.~Shen, ``Beyond the cloud: Edge inference for generative large language models in wireless networks,'' \emph{IEEE Transactions on Wireless Communications}, vol.~24, no.~1, pp. 643--658, 2025.

\bibitem{pmlr-v202-sheng23a}
Y.~Sheng, L.~Zheng, B.~Yuan, Z.~Li, M.~Ryabinin, B.~Chen, P.~Liang, C.~Re, I.~Stoica, and C.~Zhang, ``{F}lex{G}en: High-throughput generative inference of large language models with a single {GPU},'' in \emph{Proceedings of the 40th International Conference on Machine Learning}, ser. Proceedings of Machine Learning Research, vol. 202.\hskip 1em plus 0.5em minus 0.4em\relax PMLR, 23--29 Jul 2023, pp. 31\,094--31\,116.

\bibitem{kwon2023efficient}
W.~Kwon, Z.~Li, S.~Zhuang, Y.~Sheng, L.~Zheng, C.~H. Yu, J.~Gonzalez, H.~Zhang, and I.~Stoica, ``Efficient memory management for large language model serving with pagedattention,'' in \emph{Proceedings of the 29th symposium on operating systems principles}, 2023, pp. 611--626.

\bibitem{wang2024sparse}
J.~Wang, Q.~Zhu, Z.~Lin, J.~Chen, G.~Ding, Q.~Wu, G.~Gu, and Q.~Gao, ``Sparse bayesian learning-based hierarchical construction for 3d radio environment maps incorporating channel shadowing,'' \emph{IEEE Transactions on Wireless Communications}, vol.~23, no.~10, pp. 14\,560--14\,574, 2024.

\bibitem{han2019efficient}
Y.~Han, T.-H. Hsu, C.-K. Wen, K.-K. Wong, and S.~Jin, ``Efficient downlink channel reconstruction for fdd multi-antenna systems,'' \emph{IEEE Transactions on Wireless Communications}, vol.~18, no.~6, pp. 3161--3176, 2019.

\bibitem{ICLR2026_c6a4c60e}
T.~Li, C.~Chu, Y.~Zheng, B.~Zhang, N.~Gong, and C.~Xiao, ``A2asecbench: A protocol-aware security benchmark for agent-to-agent multi-agent systems,'' in \emph{International Conference on Learning Representations}, vol. 2026, 2026, pp. 122\,168--122\,191.

\bibitem{Putnoki2026}
A.~M. Putnoki and T.~Orosz, ``Cognitive and artificial intelligence evaluation framework,'' \emph{Artificial Intelligence Review}, vol.~59, p.~98, 2026.

\bibitem{han-etal-2025-token}
T.~Han, Z.~Wang, C.~Fang, S.~Zhao, S.~Ma, and Z.~Chen, ``Token-budget-aware {LLM} reasoning,'' in \emph{Findings of the {A}ssociation for {C}omputational {L}inguistics: {ACL} 2025}, Jul. 2025, pp. 24\,842--24\,855.

\bibitem{Pan2026SlowThinking}
Q.~Pan, W.~Ji, Y.~Ding, J.~Li, S.~Chen, J.~Wang, J.~Zhou, Q.~Chen, M.~Zhang, Y.~Wu, and L.~He, ``A survey of slow thinking-based reasoning llms using reinforcement learning and test-time scaling law,'' \emph{Information Processing \& Management}, vol.~63, no.~2, p. 104394, 2026.

\bibitem{qin2024toolllm}
Y.~Qin, S.~Liang, Y.~Ye, K.~Zhu, L.~Yan, Y.~Lu, Y.~Lin, X.~Cong, X.~Tang, B.~Qian \emph{et~al.}, ``Toolllm: Facilitating large language models to master 16000+ real-world apis,'' in \emph{International Conference on Learning Representations}, vol. 2024, 2024, pp. 9695--9717.

\bibitem{benrjeb2025fog}
H.~B. Rjeb, L.~Sliman, H.~Zorgati, R.~B. Djemaa, and A.~Dhraief, ``Optimizing internet of things services placement in fog computing using hybrid recommendation system,'' \emph{Future Internet}, vol.~17, no.~5, p. 201, 2025.

\bibitem{kingma2015adam}
D.~P. Kingma and J.~Ba, ``{Adam}: A method for stochastic optimization,'' in \emph{International Conference on Learning Representations (ICLR)}, San Diego, CA, USA, 2015.

\bibitem{7876802}
J.~Wang, D.~Yang, J.~Tang, and M.~C. Gursoy, ``Enabling radio-as-a-service with truthful auction mechanisms,'' \emph{IEEE Transactions on Wireless Communications}, vol.~16, no.~4, pp. 2340--2349, 2017.

\bibitem{huang2026nureasoning}
Z.~Huang, J.~Liu, R.~Song, Z.~Zhou, R.~Yang, Y.~Zhang, T.~Cai, H.~Zhang, M.~Gao, V.~Xu \emph{et~al.}, ``nureasoning: A reasoning-centric dataset and benchmark for long-tail autonomous driving,'' \emph{arXiv preprint arXiv:2605.31572}, 2026.

\bibitem{xu2020bddoia}
Y.~Xu, X.~Yang, L.~Gong, H.-C. Lin, T.-Y. Wu, Y.~Li, and N.~Vasconcelos, ``Explainable object-induced action decision for autonomous vehicles,'' in \emph{Proceedings of the IEEE/CVF Conference on Computer Vision and Pattern Recognition (CVPR)}, 2020, pp. 9523--9532.

\bibitem{bai2025qwen3vl}
\BIBentryALTinterwordspacing
S.~Bai, Y.~Cai, R.~Chen \emph{et~al.}, ``{Qwen3-VL} technical report,'' \emph{arXiv preprint arXiv:2511.21631}, 2025. [Online]. Available: \url{https://arxiv.org/abs/2511.21631}
\BIBentrySTDinterwordspacing

\end{thebibliography}

% \bibitem{ref1}
% {\it{Mathematics Into Type}}. American Mathematical Society. [Online]. Available: https://www.ams.org/arc/styleguide/mit-2.pdf

% \end{thebibliography}

\vfill

\end{document}